\documentclass[runningheads,orivec]{llncs}
\usepackage[T1]{fontenc}
\usepackage{amsmath}
\usepackage{newtxtext}
\usepackage[varvw]{newtxmath}
\usepackage{booktabs,graphicx,tikz}
\usepackage[hidelinks,bookmarksnumbered,bookmarksdepth=2]{hyperref}
\newcommand{\E}{\mathbb E}
\newcommand{\cB}{0.3718001}
\newcommand{\cU}{0.374181670}
\newcommand{\cM}{0.374170324}
\newcommand{\cex}{\frac{\sqrt{3}-1}{2}}
\newcommand{\cbip}{\frac{3-\sqrt{5}}{2}}
\title{\texorpdfstring{Beyond Maximum Entropy\\in Stationary Online Matching}{Beyond Maximum Entropy in Stationary Online Matching}}
\titlerunning{Beyond Maximum Entropy in Stationary Online Matching}
\author{Hao Ru\inst{*} \and Haofan Cao\inst{*,\dagger} \and Dikai Zhang \and Qiancheng Zhao}
\authorrunning{H. Ru et al.}
\institute{University of Leeds \and Southwest Jiaotong University}
\hypersetup{pdftitle={Beyond Maximum Entropy in Stationary Online Matching},pdfauthor={Hao Ru and Haofan Cao}}
\begin{document}
\maketitle
\begingroup
\renewcommand{\thefootnote}{\ensuremath{*}}
\footnotetext[1]{Equal Contribution}
\renewcommand{\thefootnote}{\ensuremath{\dagger}}
\footnotetext[2]{Corresponding author}
\endgroup
\begin{abstract}
A stationary online matching algorithm produces the same distribution over matchings in every arrival order. Edges are active independently, with activation probabilities summing to at most one at each vertex. We give the first known stationary algorithm for general graphs that accepts each edge with probability at least \(0.3718\) given that it is active. On bipartite graphs, maximizing entropy with edge marginals proportional to activation probabilities is optimal. We prove the conjecture of Aminian, Niazadeh, and Nuti that this method guarantees \((\sqrt{3}-1)/2\approx0.3660\) on general graphs. The key is a sharp lower bound on the probability that two vertices are both free. Each matching has probability proportional to the product of its edge weights. A four-cycle with rarely active diagonals shows that no reweighting can do better. Our algorithm randomly chooses between two such distributions before the first arrival. On the four-cycle, one favors the sides and the other the diagonals. In general, the first targets a higher acceptance rate on every edge. We show that competition for common neighbors limits the shortfalls, so the second can cover them all. The algorithm runs in expected polynomial time for rational inputs. Even on simple graphs, no stationary algorithm can guarantee \(0.3742\).
\end{abstract}

\section{Introduction}\label{sec:introduction}
Any edge can arrive last in an online matching problem. The algorithm can accept it only if both endpoints are still free. A \emph{stationary} algorithm must produce the same distribution on matchings in every arrival order. That single distribution must therefore leave room for every possible last edge.

We study this constraint in online contention resolution for matchings~\cite{ANN}. Each edge is active independently with a known probability. The algorithm must accept or reject it on arrival, and the accepted edges must form a matching of active edges. A guarantee of \(\alpha\) means that every edge is accepted with probability at least \(\alpha\) conditional on being active. We assume that the activation probabilities at each vertex sum to at most one. Stationarity makes it possible to reuse an allocation rule as resources become available again~\cite{ANN}.

On bipartite graphs, Aminian, Niazadeh, and Nuti~\cite{ANN} obtained the optimal stationary guarantee by maximizing entropy. Prescribing the same conditional acceptance probability \(\alpha\) on each edge leaves every vertex free with probability at least \(1-\alpha\). Under the maximum-entropy distribution with these marginals, the two endpoints of an edge are positively correlated in their availability. Both are therefore free with probability at least \((1-\alpha)^2\). When \((1-\alpha)^2\ge\alpha\), this probability suffices to implement the distribution online (Sect.~\ref{sec:model}). Equality gives the bipartite optimum \(\cbip\approx0.38197\).

On general graphs the correlation can reverse. Consider a four-cycle whose sides are active with probability \((1-\varepsilon)/2\) and whose two diagonals are active with probability \(\varepsilon\)~\cite[Example~1]{MMG}. The endpoints of a diagonal compete for the same two neighbors. If the diagonal arrives last, even one accepted side rules it out. A guarantee of \(\alpha\) therefore requires the probability of selecting no side to be at least \(\alpha\), however small \(\varepsilon\) is.

Aminian et al.~\cite[Proposition EC.1 and Sect.~8]{ANN} used this instance to bound the maximum-entropy guarantee with proportional marginals by \(\cex\approx0.36603\). They proved a lower bound of \(1/3\) and conjectured that the four-cycle is extremal. The example leaves open whether the same obstruction limits all stationary algorithms.

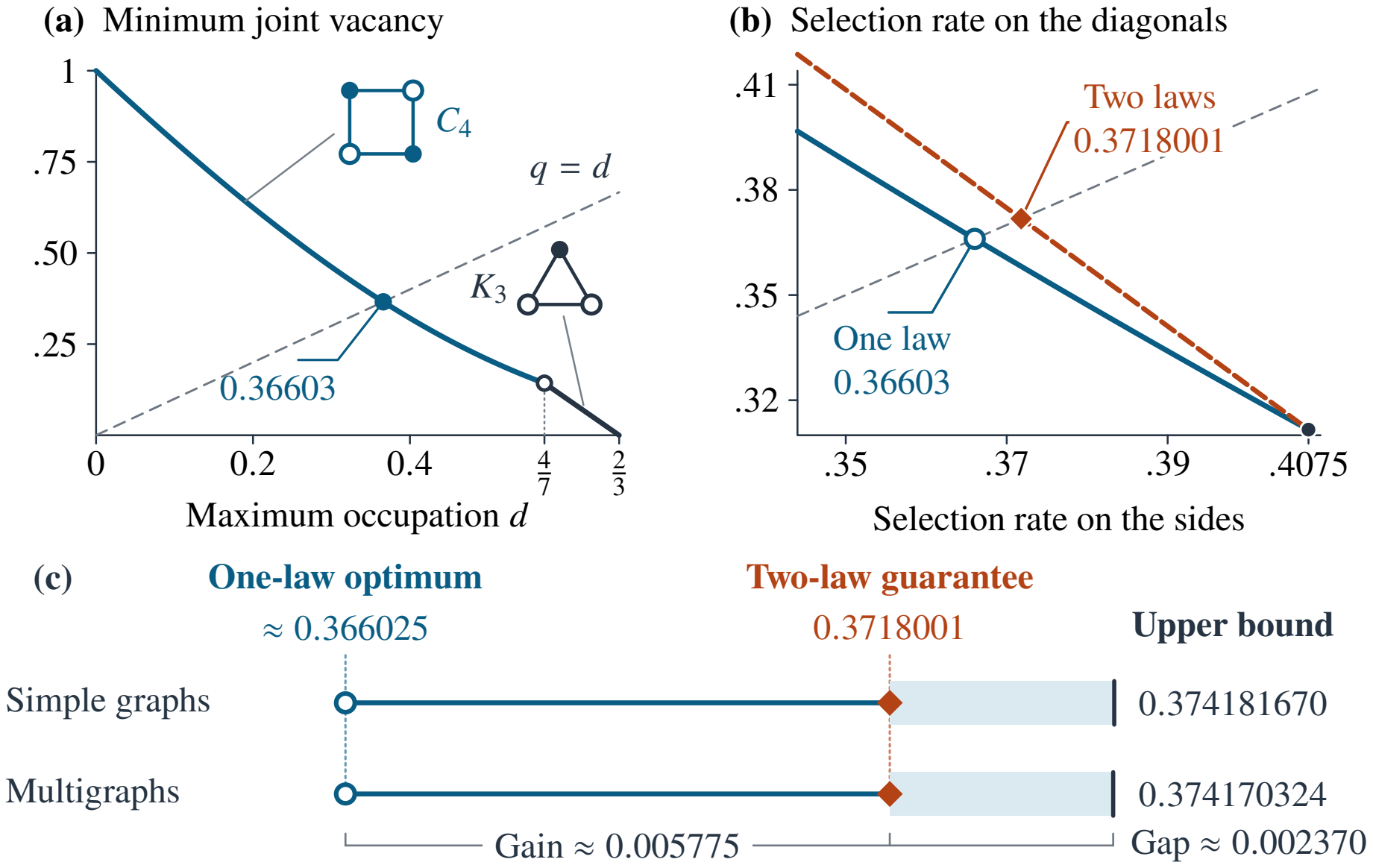
\begin{figure}[t]
\centering
\begin{tikzpicture}[x=1pt,y=1pt,font=\small,inner sep=.5pt,line cap=round,line join=round,
    axis/.style={draw=ink,line width=.48pt},guide/.style={draw=ink!66,dash pattern=on 3pt off 2pt,line width=.55pt},
    pointer/.style={draw=ink!62,line width=.48pt},curve/.style={draw=sea,line width=1.35pt},
    mix/.style={draw=rust,line width=1.25pt,dash pattern=on 4pt off 1.7pt}]
\definecolor{ink}{HTML}{253342}
\definecolor{sea}{HTML}{095D84}
\definecolor{rust}{HTML}{B34215}
\begin{scope}
\node[anchor=west] at (-14,104) {\textbf{(a)}\enspace Minimum joint vacancy};
\draw[axis] (0,92)--(0,0)--(132,0);
\draw[axis] (0.0000,0.0000) -- ++(0,-2.1) node[below=1.1pt] {\(0\)};
\draw[axis] (39.6000,0.0000) -- ++(0,-2.1) node[below=1.1pt] {\(0.2\)};
\draw[axis] (79.2000,0.0000) -- ++(0,-2.1) node[below=1.1pt] {\(0.4\)};
\draw[axis] (113.1429,0.0000) -- ++(0,-2.1) node[below=1.1pt] {\(\frac47\)};
\draw[axis] (132.0000,0.0000) -- ++(0,-2.1) node[below=1.1pt] {\(\frac23\)};
\draw[axis] (0.0000,23.0000) -- ++(-2.1,0) node[left=1.8pt] {\(.25\)};
\draw[axis] (0.0000,46.0000) -- ++(-2.1,0) node[left=1.8pt] {\(.50\)};
\draw[axis] (0.0000,69.0000) -- ++(-2.1,0) node[left=1.8pt] {\(.75\)};
\draw[axis] (0.0000,92.0000) -- ++(-2.1,0) node[left=1.8pt] {\(1\)};
\node at (66,-21) {Maximum occupation \(d\)};
\draw[guide] (0,0)--(132,61.3333) node[above left=1pt,ink] {\(q=d\)};
\draw[pointer,densely dotted] (113.1429,0)--(113.1429,13.1429);
\draw[curve] plot coordinates {
(0.0000,92.0000)
(1.1314,90.9501)
(2.2629,89.9032)
(3.3943,88.8595)
(4.5257,87.8189)
(5.6571,86.7815)
(6.7886,85.7474)
(7.9200,84.7166)
(9.0514,83.6892)
(10.1829,82.6653)
(11.3143,81.6449)
(12.4457,80.6280)
(13.5771,79.6148)
(14.7086,78.6052)
(15.8400,77.5994)
(16.9714,76.5974)
(18.1029,75.5993)
(19.2343,74.6051)
(20.3657,73.6150)
(21.4971,72.6289)
(22.6286,71.6470)
(23.7600,70.6693)
(24.8914,69.6958)
(26.0229,68.7268)
(27.1543,67.7621)
(28.2857,66.8020)
(29.4171,65.8465)
(30.5486,64.8956)
(31.6800,63.9494)
(32.8114,63.0081)
(33.9429,62.0716)
(35.0743,61.1401)
(36.2057,60.2136)
(37.3371,59.2922)
(38.4686,58.3760)
(39.6000,57.4651)
(40.7314,56.5596)
(41.8629,55.6595)
(42.9943,54.7649)
(44.1257,53.8760)
(45.2571,52.9927)
(46.3886,52.1152)
(47.5200,51.2435)
(48.6514,50.3777)
(49.7829,49.5180)
(50.9143,48.6644)
(52.0457,47.8170)
(53.1771,46.9758)
(54.3086,46.1410)
(55.4400,45.3126)
(56.5714,44.4907)
(57.7029,43.6755)
(58.8343,42.8669)
(59.9657,42.0650)
(61.0971,41.2701)
(62.2286,40.4820)
(63.3600,39.7009)
(64.4914,38.9269)
(65.6229,38.1601)
(66.7543,37.4005)
(67.8857,36.6482)
(69.0171,35.9033)
(70.1486,35.1658)
(71.2800,34.4358)
(72.4114,33.7134)
(73.5429,32.9987)
(74.6743,32.2917)
(75.8057,31.5925)
(76.9371,30.9011)
(78.0686,30.2177)
(79.2000,29.5421)
(80.3314,28.8746)
(81.4629,28.2152)
(82.5943,27.5639)
(83.7257,26.9207)
(84.8571,26.2857)
(85.9886,25.6590)
(87.1200,25.0405)
(88.2514,24.4304)
(89.3829,23.8286)
(90.5143,23.2352)
(91.6457,22.6502)
(92.7771,22.0736)
(93.9086,21.5055)
(95.0400,20.9458)
(96.1714,20.3947)
(97.3029,19.8520)
(98.4343,19.3177)
(99.5657,18.7920)
(100.6971,18.2748)
(101.8286,17.7661)
(102.9600,17.2658)
(104.0914,16.7741)
(105.2229,16.2908)
(106.3543,15.8159)
(107.4857,15.3495)
(108.6171,14.8915)
(109.7486,14.4418)
(110.8800,14.0005)
(112.0114,13.5676)
(113.1429,13.1429)
};
\draw[ink,line width=1.3pt] (113.1429,13.1429)--(132,0);
\filldraw[ink,fill=white,line width=.9pt] (113.1429,13.1429) circle (1.75pt);
\filldraw[sea,fill=sea,line width=.4pt] (72.4730,33.6743) circle (2pt);
\draw[sea,line width=.6pt] (72.4730,33.6743)--(61,19)--(51,19);
\node[sea] at (46,12) {\(0.36603\)};
\draw[pointer] (60,76)--(37.6200,59.0627);
\draw[sea,line width=.85pt] (64,71) rectangle (80,87);
\foreach \p in {(64,71),(80,87)} \filldraw[sea,fill=white,line width=1pt] \p circle (2.3pt);
\foreach \p in {(64,87),(80,71)} \fill[sea] \p circle (2.2pt);
\node[anchor=west,sea] at (85,79) {\(C_4\)};
\draw[pointer] (118,30)--(123,7.6);
\draw[ink,line width=.85pt] (109,33)--(117,46.86)--(125,33)--cycle;
\foreach \p in {(109,33),(125,33)} \filldraw[ink,fill=white,line width=1pt] \p circle (2.3pt);
\fill[ink] (117,46.86) circle (2.2pt);
\node[anchor=east,ink] at (105,37) {\(K_3\)};
\end{scope}
\begin{scope}[xshift=177pt]
\node[anchor=west] at (-18,104) {\textbf{(b)}\enspace Selection rate on the diagonals};
\draw[axis] (0,92)--(0,0)--(132,0);
\draw[axis] (12.1846,0.0000) -- ++(0,-2.1) node[below=1.1pt] {\(.35\)};
\draw[axis] (52.8000,0.0000) -- ++(0,-2.1) node[below=1.1pt] {\(.37\)};
\draw[axis] (93.4154,0.0000) -- ++(0,-2.1) node[below=1.1pt] {\(.39\)};
\draw[axis] (128.9538,0.0000) -- ++(0,-2.1) node[below=1.1pt] {\(.4075\)};
\draw[axis] (0.0000,8.8462) -- ++(-2.1,0) node[left=1.8pt] {\(.32\)};
\draw[axis] (0.0000,35.3846) -- ++(-2.1,0) node[left=1.8pt] {\(.35\)};
\draw[axis] (0.0000,61.9231) -- ++(-2.1,0) node[left=1.8pt] {\(.38\)};
\draw[axis] (0.0000,88.4615) -- ++(-2.1,0) node[left=1.8pt] {\(.41\)};
\node at (66,-21) {Selection rate on the sides};
\draw[guide] (0.0000,30.0769)--(132.0000,87.5769);
\draw[curve] plot coordinates {
(0.0000,76.7174)
(2.3446,75.2673)
(4.6892,73.8201)
(7.0338,72.3759)
(9.3785,70.9345)
(11.7231,69.4961)
(14.0677,68.0607)
(16.4123,66.6281)
(18.7569,65.1985)
(21.1015,63.7719)
(23.4462,62.3482)
(25.7908,60.9274)
(28.1354,59.5096)
(30.4800,58.0948)
(32.8246,56.6830)
(35.1692,55.2741)
(37.5138,53.8682)
(39.8585,52.4653)
(42.2031,51.0654)
(44.5477,49.6685)
(46.8923,48.2747)
(49.2369,46.8838)
(51.5815,45.4959)
(53.9262,44.1111)
(56.2708,42.7293)
(58.6154,41.3505)
(60.9600,39.9747)
(63.3046,38.6020)
(65.6492,37.2323)
(67.9938,35.8657)
(70.3385,34.5022)
(72.6831,33.1417)
(75.0277,31.7843)
(77.3723,30.4299)
(79.7169,29.0786)
(82.0615,27.7304)
(84.4062,26.3853)
(86.7508,25.0433)
(89.0954,23.7043)
(91.4400,22.3685)
(93.7846,21.0358)
(96.1292,19.7061)
(98.4738,18.3796)
(100.8185,17.0562)
(103.1631,15.7359)
(105.5077,14.4188)
(107.8523,13.1048)
(110.1969,11.7939)
(112.5415,10.4861)
(114.8862,9.1815)
(117.2308,7.8801)
(119.5754,6.5818)
(121.9200,5.2866)
(124.2646,3.9946)
(126.6092,2.7058)
(128.9538,1.4201)
};
\draw[mix] (0.0000,96.1354)--(128.9538,1.4201);
\filldraw[white,fill=ink,line width=.55pt] (128.9538,1.4201) circle (2pt);
\draw[sea,line width=.65pt] (44.7285,49.5609)--(34,31)--(23,31);
\node[sea,align=center] at (24,19) {One law\\\(0.36603\)};
\draw[rust,line width=.65pt] (56.4556,54.6693)--(68,79)--(70,79);
\node[rust,align=center,fill=white,inner sep=1pt] at (89,80) {Two laws\\\(0.3718001\)};
\filldraw[sea,fill=white,line width=1pt] (44.7285,49.5609) circle (2.3pt);
\filldraw[white,fill=rust,line width=.48pt] (56.4556,54.6693) ++(0,3.1)--++(3.1,-3.1)--++(-3.1,-3.1)--++(-3.1,3.1)--cycle;
\end{scope}
\end{tikzpicture}\par\medskip
\begin{tikzpicture}[x=1pt,y=1pt,font=\small,inner sep=0pt,line cap=round]
\definecolor{sea}{HTML}{095D84}
\definecolor{rust}{HTML}{B34215}
\definecolor{ink}{HTML}{253342}
\definecolor{gap}{HTML}{DBEAF1}
\node[anchor=west,ink] at (8,74) {\textbf{(c)}};
\def\singleX{87}
\def\doubleX{224.35342}
\def\simpleX{281}
\def\multiX{280.73013}
\node[sea] at (\singleX,74) {\textbf{One-law optimum}};
\node[sea] at (\singleX,62) {\(\approx 0.366025\)};
\node[rust] at (\doubleX,74) {\textbf{Two-law guarantee}};
\node[rust] at (\doubleX,62) {\(\cB\)};
\node[ink] at (311,62) {\textbf{Upper bound}};
\draw[sea!60,densely dotted,line width=.6pt] (\singleX,55)--(\singleX,20);
\draw[rust!65,densely dotted,line width=.6pt] (\doubleX,55)--(\doubleX,20);
\foreach \y/\bound/\name/\rateLabel in {43/\simpleX/Simple graphs/\cU,20/\multiX/Multigraphs/\cM}{
  \node[anchor=west,ink] at (1,\y) {\name};
  \draw[sea,line width=1.25pt] (\singleX,\y)--(\doubleX,\y);
  \fill[gap] (\doubleX,\y-5.5) rectangle (\bound,\y+5.5);
  \draw[ink,line width=1.05pt] (\bound,\y-5.5)--(\bound,\y+5.5);
  \filldraw[sea,fill=white,line width=1.15pt] (\singleX,\y) circle (2.35pt);
  \filldraw[rust,fill=rust] (\doubleX,\y+3)--++(3,-3)--++(-3,-3)--++(-3,3)--cycle;
  \node[ink,anchor=west] at (287,\y) {\(\rateLabel\)};
}
\draw[ink!65,line width=.5pt] (\singleX,10)--(\singleX,7)--(\doubleX,7)--(\doubleX,10);
\draw[ink!65,line width=.5pt] (\doubleX,7)--(\multiX,7)--(\multiX,10);
\node[ink,fill=white,inner xsep=3pt,font=\footnotesize] at (155.677,7) {Gain \(\approx 0.005775\)};
\node[ink,font=\footnotesize,anchor=west] at (285,7) {Gap \(\approx 0.002370\)};
\end{tikzpicture}
\caption{(a) Minimum joint vacancy of the marked vertices for maximum occupation at most \(d\). (b) Four-cycle rates as \(\varepsilon\to0\). The solid curve varies the side weight with diagonal weights \(\varepsilon\). The dashed line mixes the law at the right endpoint with one supported on the diagonals. Gray lines mark equal coordinates. (c) The shaded intervals contain the optimal stationary guarantees.}
\label{fig:vac}
\end{figure}

\paragraph{Results.}
We prove the conjecture and show that mixing two maximum-entropy distributions beats the bound. The key is that a single distribution of this form ties the selection rates on the sides to the probability of leaving all four sides unselected.

A \emph{product law} assigns each matching probability proportional to the product of its edge weights. It maximizes entropy for its marginals. For these laws we determine the minimum probability that two vertices are free together, their \emph{joint vacancy} (Theorem~\ref{thm:vac}). The extremal graph changes from a four-cycle to a triangle when the maximum probability of covering a vertex reaches \(4/7\) (Fig.~\ref{fig:vac}a). The four-cycle determines the exact guarantee \(\cex\) of one product law, even when all edge weights can vary independently (Theorem~\ref{thm:product}).

Two product laws give a guarantee of \(\cB\) (Theorem~\ref{thm:main-algo}). On the four-cycle, one law favors the sides and the other selects only diagonals (Fig.~\ref{fig:vac}b). On a general graph, the first law aims for a rate above the desired guarantee on every edge. Edges that fall short can compete for the same neighbors. We show that this competition also limits their shortfalls, so one more law can cover them all.

To bound all stationary algorithms, we connect many two-edge stars and place a rare edge between the leaves of each star. After contracting the stars, the selected edges between them form paths and cycles. Counting how paths split when an edge is removed gives upper bounds of \(\cU\) on simple graphs and \(\cM\) with parallel edges (Theorem~\ref{thm:upper}, Fig.~\ref{fig:vac}c). Thus general graphs admit a strictly smaller guarantee than bipartite graphs even when the activation vector lies in the matching polytope.

\paragraph{Related work.}
Feldman, Svensson, and Zenklusen~\cite{FSZ} introduced online contention resolution for Bayesian selection problems. For general graphs in adversarial edge order, MacRury, Ma, and Grammel~\cite{MMG} proved a guarantee of \(0.344\) without requiring stationarity. Ma, MacRury, and Nuti~\cite[Theorem~1.1]{MMN} attained \(\cbip\) in the limit of vanishing edge probabilities on simple graphs. Our algorithm accommodates arbitrary edge probabilities under the vertex constraints. Our upper bounds rely on stationarity.

\section{Stationary distributions on matchings}\label{sec:model}
Let \(G=(V,E)\) be a finite loopless multigraph. Each edge \(e\) is active independently with known probability \(x_e\). We omit edges with \(x_e=0\). An adversary fixes the arrival order independently of the activations and the algorithm's random choices. When an edge arrives, the algorithm observes its activation and decides irrevocably whether to accept it. Accepted edges must be active and form a matching \(M\). A vertex is \emph{free} in a matching if no edge of the matching covers it.

Write \(p_e=\Pr[e\in M]\) for the probability that the algorithm selects \(e\). Since it can select only active edges, the \emph{selection rate} is
\[
 \Pr[e\in M\mid e\text{ is active}]=p_e/x_e .
\]
A scheme is \(\alpha\)-selectable if every edge has rate at least \(\alpha\) in every order. It is \emph{stationary} if the distribution of \(M\) is the same in every order.

For any vector \(z\) indexed by edges, write \(z(v)=\sum_{e\ni v}z_e\). Thus \(x(v)\) is the expected number of active edges at \(v\), and \(p(v)\) is the probability that \(v\) is covered, since at most one incident edge is selected. Our algorithms require only \(x(v)\le1\) for all \(v\). Our upper bounds use inputs in the matching polytope \(P(G)\), the convex hull of incidence vectors of matchings.

\paragraph{Stationary implementation.}
For a matching \(S\) and an edge \(e\) whose endpoints are free in \(S\), write \(S+e=S\cup\{e\}\). Aminian et al.~\cite[Proposition 2]{ANN} characterized the distributions \(\mu\) that a stationary scheme can realize. The necessary and sufficient condition is the \emph{insertion inequality}
\begin{equation}\label{eq:cap}
 (1-x_e)\mu(S+e)\le x_e\mu(S)
 \qquad\text{for every such } S,e .
\end{equation}
For necessity, place \(e\) last. If the earlier decisions selected \(S\), the output is \(S\) or \(S+e\). Independently of those decisions, \(e\) is active with probability \(x_e\), which gives \eqref{eq:cap}.

Conversely, draw a tentative matching from \(\mu\). When \(e\) arrives, remove it if present, leaving \(S\). If \(e\) is active and both endpoints are free in \(S\), accept it and add it to \(S\) with probability
\[
 \frac{\mu(S+e)}{x_e\big(\mu(S)+\mu(S+e)\big)} .
\]
Otherwise reject it. By \eqref{eq:cap} this is a valid probability. Averaging over activation restores the conditional law of \(e\) given the other edges. Each update preserves \(\mu\) and leaves all earlier decisions fixed.

\paragraph{Product distributions.}
Assign a nonnegative weight \(w_e\) to each edge. The monomer--dimer distribution~\cite{HL} gives a matching \(M\) probability
\[
 \mu(M)=\frac{1}{Z_G(w)}\prod_{e\in M}w_e,\qquad
 Z_G(w)=\sum_{S\text{ matching}}\prod_{e\in S}w_e .
\]
This \emph{product law} maximizes entropy among distributions with the same marginals. Indeed, all such distributions give the same expectation of \(\log\mu(M)\), so the claim follows from nonnegativity of relative entropy.

Inserting \(e\) multiplies the weight of a matching by \(w_e\). Thus a product law satisfies \eqref{eq:cap} precisely when \((1-x_e)w_e\le x_e\) for every edge. Such a law is \emph{individually feasible}. A mixture of individually feasible laws can be implemented by choosing one law before the first arrival and using it throughout.

For distinct \(u,v\), let \(q_{uv}\) be the probability that both are free, their \emph{joint vacancy}. Adding \(e=uv\) pairs each such matching with a matching containing \(e\). Thus
\begin{equation}\label{eq:activity}
 p_e=w_e q_{uv},\qquad q_{uv}=\Pr[u,v\text{ both free}] .
\end{equation}
Hence achieving rate \(\alpha\) on \(e\) requires \(q_{uv}\ge(1-x_e)\alpha\). For a rare edge this lower bound approaches \(\alpha\).

Parallel edges joining \(u,v\) form a \emph{bundle}. A matching uses at most one of them, so replacing the bundle by one edge of weight \(\sum_{e=uv}w_e\) preserves all vertex probabilities. Our constructions impose the stronger bound \(w_e\le x_e\). When fitting weights, we can therefore replace the bundle by an edge with activation \(x_{uv}=\sum_{e=uv}x_e\) and split its fitted weight in proportion to the original \(x_e\). Each original edge inherits the bundle's rate. After merging, \(z_{uv}\) denotes the entry of \(z\) on \(uv\), with \(z_{uv}=0\) for missing edges and \(z_{uu}=0\).

\section{A sharp bound on joint vacancy}\label{sec:vacancy}
With proportional marginals \(p_e=\alpha x_e\), every vertex is covered with probability at most \(\alpha\). By \eqref{eq:activity}, a lower bound \(q_{uv}\ge\alpha\) would give \(w_{uv}\le x_{uv}\). A union bound gives only \(q_{uv}\ge1-2\alpha\), enough for \(\alpha=1/3\). To improve this guarantee we determine exactly how small the joint vacancy can be.

\begin{theorem}\label{thm:vac}
If a product law covers each vertex with probability at most \(d\), then for all distinct \(u,v\),
\begin{equation}\label{eq:envelope}
 q_{uv}\ge c(d)=
 \begin{cases}
 \sqrt{d^2+(1-d)^2}-d,&0\le d\le4/7,\\
 1-3d/2,&4/7<d<2/3,\\
 0,&2/3\le d\le1 .
 \end{cases}
\end{equation}
The bound is sharp. For \(0<d<4/7\), equality requires opposite vertices of a four-cycle. For \(4/7<d<2/3\), it requires two vertices of a triangle. At \(4/7\) either is possible. In each case the indicated graph is a component with equal edge weights after zero weights are removed and parallel edges are merged.
\end{theorem}

In each extremal graph the two marked vertices in Fig.~\ref{fig:vac}a are free together only in the empty matching. With common edge weight \(t\), direct enumeration gives
\[
\begin{array}{lcc}
\toprule
 &q_{uv}&d\\ \midrule
 \text{Four-cycle}&1/(1+4t+2t^2)&(2t+2t^2)/(1+4t+2t^2)\\
 \text{Triangle}&1/(1+3t)&2t/(1+3t)\\
\bottomrule
\end{array}
\]
Eliminating \(t\) yields the two curves in \eqref{eq:envelope}. The smaller value comes from the four-cycle for \(0<d<4/7\) and the triangle for \(4/7<d<2/3\). On the triangle \(q_{uv}\to0\) as \(t\to\infty\), so the last branch is an infimum.

\subsection{Competition for neighbors}
Deleting the two marked vertices of the four-cycle leaves two isolated vertices. Each endpoint can choose either neighbor, but they cannot both choose the same one. On a larger graph, even distinct choices can interfere because the two neighbors need not be free independently. We bound these two losses together.

Since \(c\) is decreasing up to \(2/3\), we may take \(d=\max_i p(i)\). Choose a pair \(u,v\) of minimum joint vacancy and write \(q=q_{uv}\) for the rest of the proof. It suffices to treat \(0<d<2/3\) and show that \(q\le c(d)\) forces equality. Draw a matching of \(H=G-\{u,v\}\) with the inherited weights. Write \(m_i\) for the probability that \(i\) is free in \(H\). Missing edges have weight zero. Relative to leaving both endpoints free, the weights of matching only \(u\), only \(v\), or both to vertices of \(H\) are
\[
 A=\sum_i w_{ui}m_i,\quad B=\sum_i w_{vi}m_i,\quad
 C=\sum_{i\ne j}w_{ui}w_{vj}\Pr[i,j\text{ free in }H].
\]
For instance, \(qA=1-p(v)-q\), and \(q(C+w_{uv})=p(u)+p(v)+q-1\). The empty matching ensures \(q>0\). The relative weight of covering just one specified endpoint is at least \(h=(1-d-q)/q\). Thus
\begin{equation}\label{eq:extend}
 A,B\ge h,\qquad C+w_{uv}\le d/q-h\le\min\{h^2/2,h\}.
\end{equation}
The two bounds on \(d/q-h\) are equivalent to \(q^2+2dq\le(1-d)^2\) and \(q\le1-3d/2\), respectively. Both follow from \(q\le c(d)\).

\begin{figure}[!htb]
\centering
\includegraphics[width=0.92\linewidth]{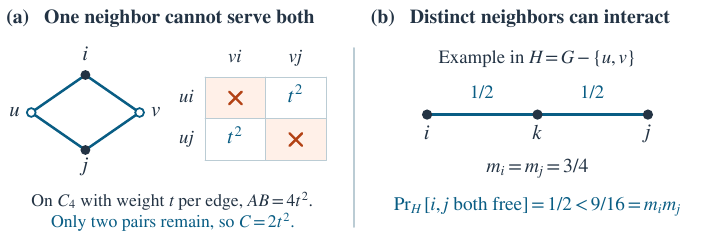}
\vspace{-1.8em}
\caption{Two contributions to \(AB-C\). (a) On the four-cycle, two of the four pairs of choices use the same neighbor. (b) In a separate example, \(H\) is a path with both edge weights \(1/2\). Its endpoints are free together only in the empty matching.}
\label{fig:neighbors}
\end{figure}

Independent choices in two copies of \(H\) would give weight \(AB\). The difference \(AB-C\) reflects competition for a single neighbor and dependence between distinct neighbors (Fig.~\ref{fig:neighbors}). We first control the latter by exchanging an alternating path.
\vspace{-1.7em}
\vspace{-1.8em}
\begin{lemma}\label{lem:switch}
Fix a vertex \(i\) of \(H\). Draw independent matchings of \(H\) and \(H-i\), in that order. Write \(m'_j\) for the vacancy of \(j\) in \(H-i\). Let \(\delta_i\) be the probability that the first covers \(i\) and path from \(i\) in symmetric difference has even length. If \(L_i=\sum_{j\in V(H)}w_{ij}>0\), then
\[
 \sum_{j\ne i}(m_j-m'_j)_+
 \le\delta_i\le 1-m_i-\frac{(1-m_i)^2}{m_i L_i}.
\]
Here \(t_+=\max\{t,0\}\). If \(L_i=0\), the sum and \(\delta_i\) are zero.
\end{lemma}
\begin{proof}
The second matching has the law on \(H\) conditioned to leave \(i\) free. Swapping a component of the symmetric difference disjoint from \(i\) preserves the conditioning and the product of the weights, so its contribution to \(m_j-m'_j\) cancels. On the path from \(i\), only the far endpoint contributes, with sign \(+1\) for even length and \(-1\) for odd length. Summing the positive parts proves the first inequality.

The first matching uses \(ik\) with probability \(m_i w_{ik}m'_k\). For the path to have even length, the second matching must cover \(k\). By independence and Cauchy--Schwarz,
\[
 \delta_i\le m_i\sum_k w_{ik}m'_k(1-m'_k)
 \le 1-m_i-\frac{(1-m_i)^2}{m_i L_i},
\]
where \(m_i\sum_k w_{ik}m'_k=1-m_i\). \qed
\end{proof}

Competition for a single neighbor is limited by that neighbor's own occupation. If the two incident weights are too large, either the neighbor is covered with probability above \(d\) or it belongs to a pair with joint vacancy below \(q\).

\begin{lemma}\label{lem:attachment}
Either \(q=c(d)\) with one of the components in Theorem~\ref{thm:vac}, or every \(i\in V(H)\) adjacent to \(u\) or \(v\) in \(G\) satisfies
\[
 \min\{w_{ui},w_{vi}\}<1,\qquad
 w_{ui}+w_{vi}\le\max\{h,2h-2\}.
\]
\end{lemma}
Appendix~\ref{app:attachment} proves the lemma by counting extensions that cover \(i\), using Lemma~\ref{lem:switch} when one of the weights exceeds one.

\begin{proof}[Theorem~\ref{thm:vac}]
Assume the second alternative of Lemma~\ref{lem:attachment}. Choosing \(i\) twice contributes \(m_i^2w_{ui}w_{vi}\) to \(AB-C\). For distinct \(i,j\), the contribution is \(w_{ui}w_{vj}m_i(m_j-m'_j)\), since conditioning on \(i\) being free deletes \(i\). The factor \(m_i(m_j-m'_j)\) is symmetric in \(i,j\). On its positive part apply \(2w_{ui}w_{vj}\le w_{ui}^2+w_{vj}^2\), use Lemma~\ref{lem:switch} for each endpoint. Then 
\begin{align*}
 AB-C
 &\le\sum_i m_i\bigl[m_iw_{ui}w_{vi}
                  +\delta_i(w_{ui}^2+w_{vi}^2)/2\bigr]\\
 &\le\sum_i m_i\max\{m_i+\delta_i,2\delta_i\}
             \left(\frac{w_{ui}+w_{vi}}2\right)^2 .
\end{align*}
For the second line, fix the sum of the two weights. The bracket is affine in their product, so it is maximized when the weights are equal or one is zero.

Lemma~\ref{lem:switch} gives \(m_i+\delta_i\le1\), strictly if \(m_i<1\). For the other term we need
\[
 \delta_i(w_{ui}+w_{vi})<\max\{h/2,h-1\}.
\]
Maximizing the bound in Lemma~\ref{lem:switch} over \(m_i\) gives
\(\delta_i\le(\sqrt{1+L_i}-1)/(\sqrt{1+L_i}+1)\).
By the minimality of \(q\) and \eqref{eq:activity}, the incident weights at any vertex sum to at most \(d/q\le2h\). If \(h\le4\), then \(L_i<8\) at every neighbor, so \(\delta_i<1/2\). If \(h>4\), then \(\sqrt{1+L_i}<h\) and \(w_{ui}+w_{vi}\le h+1\) by \eqref{eq:high} in Appendix~\ref{app:attachment}. Both cases give the required bound.

Thus each summand in the second line of the bound on \(AB-C\) is at most
\(m_i(w_{ui}+w_{vi})\max\{h/2,h-1\}/2\).
Summing and using \(A,B\ge h\) gives
\[
 C\ge AB-\max\{h/2,h-1\}\frac{A+B}{2}
 \ge\min\{h^2/2,h\}.
\]
Equality is forced throughout by \eqref{eq:extend}. Thus \(q=c(d)\), \(A=B=h\) and \(w_{uv}=0\). Each neighbor used must have \(m_i=1\) and \(w_{ui}=w_{vi}=\max\{h/2,h-1\}\). Since one weight is below one, \(h<2\). Exactly two neighbors supply \(A=h\), and both are isolated in \(H\). Together with \(u,v\) they form the claimed four-cycle. \qed
\end{proof}

\vspace{-1.5em}

\subsection{The optimal guarantee of a single product law}\label{sec:product}

\vspace{-0.2em}
Suppose \(x(v)\le b\le1\) for every vertex. With marginals \(p_e=\alpha x_e\), the maximum occupation is at most \(b\alpha\). The curves \(q=c(b\alpha)\) and \(q=\alpha\) intersect on the four-cycle branch, where \(1-b\alpha=\sqrt{1+2b}\,\alpha\). We show that this intersection gives the optimal rate even when the marginals may vary across edges.

\begin{theorem}\label{thm:product}
For \(0<b\le1\), the optimal universal guarantee of a stationary scheme with a single product law is
\[
 \alpha(b)=\frac{1}{b+\sqrt{1+2b}} .
\]
A maximum-entropy law with marginals \(\alpha(b) x_e\) attains it whenever \(x(v)\le b\) at every vertex. The upper bound holds even for simple graphs with \(x\in bP(G)\).
\end{theorem}

\begin{proof}
For target marginals \(y_e>0\), choose weights \(0<w_e\le x_e\) minimizing
\begin{equation}\label{eq:fit}
 \log Z_G(w)-\sum_e y_e\log w_e .
\end{equation}
When a target is zero we omit the edge and assign it weight zero. The objective diverges if any remaining weight tends to zero. Its Hessian in the log weights is the covariance matrix of the edge indicators, positive definite since the empty and singleton matchings all have positive probability. We call this minimization \emph{fitting} the weights to \(y\).

The derivative with respect to \(\log w_e\) is \(p_e-y_e\). It vanishes below the bound \(x_e\) and is nonpositive at the bound. Hence for \(e=uv\),
\begin{equation}\label{eq:capped}
 p_e=\min\{y_e,x_eq_{uv}\},\qquad
 p_e<y_e\ \Longrightarrow\ w_e=x_e .
\end{equation}
For \(y_e=\alpha(b)x_e\), we have \(p(v)\le y(v)\le b\alpha(b)\). Hence \(q_{uv}\ge c(b\alpha(b))=\alpha(b)\) and \eqref{eq:capped} gives \(p=y\). The law is feasible by \eqref{eq:cap} and maximizes entropy by Sect.~\ref{sec:model}.

For the converse, give the four-cycle sides activation \(b(1-\varepsilon)/2\) and both diagonals activation \(b\varepsilon\). Dividing by \(b\) gives the marginals of a random perfect matching that chooses the diagonals with probability \(\varepsilon\) and otherwise selects a uniform pair of opposite sides. Thus \(x\in bP(G)\).

Suppose a product law guarantees rate \(\alpha\) as \(\varepsilon\downarrow0\). By \eqref{eq:cap} the weights stay bounded and the diagonal weights vanish. Pass to a convergent subsequence. The limiting probability \(q\) of the empty matching is at least \(\alpha\), since either diagonal can arrive last. If opposite sides have limiting weights \(s\le t\), the lighter side has marginal \(qs(1+t)\ge b\alpha/2\). Consequently \(1+2t\ge\sqrt{1+2b\alpha/q}\). The nonempty matchings supported on this pair have total weight
\[
 s+t+st=t+s(1+t)\ge \frac{\sqrt{1+2b\alpha/q}-1}{2}+\frac{b\alpha}{2q}.
\]
Each nonempty matching on the cycle is counted in exactly one of the two pairs. Adding their contributions and the empty matching, then multiplying by \(q\), gives
\[
 1\ge \sqrt{q^2+2b\alpha q}+b\alpha
 \ge \alpha\big(\sqrt{1+2b}+b\big).
\]

Taking \(b=1\) gives the conjectured value \(\alpha(1)=\cex\). \qed
\end{proof}

\section{A mixture of two product laws}\label{sec:rule}

On the four-cycle, increasing the weight of every side raises the rate on the sides at the expense of diagonals. A second law can select both diagonals because they are disjoint (Fig.~\ref{fig:vac}b). In a general graph, edges that need a second chance may share endpoints.

\begin{theorem}\label{thm:main-algo}
If \(x(v)\le1\) for every vertex, a mixture of two individually feasible product laws guarantees \(\beta=\cB\). For rational inputs and \(\varepsilon>0\), deterministic preprocessing and exact sampling give a stationary scheme with guarantee \(\beta-\varepsilon\) in expected time polynomial in the input length and \(1/\varepsilon\).
\end{theorem}

\subsection{Choosing the two sets of weights}
Merge parallel edges. At every vertex \(v\) with \(x(v)<1\), add an edge of activation probability \(1-x(v)\) to a private leaf. This gives \(x(v)=1\) at every original vertex.

Fit the first law \(\mu\) to \(Tx\) by \eqref{eq:fit}, with \(T=0.4075\). Write \(p_e\) and \(q_{uv}\) for its marginals and joint vacancies. Choose \(\mu\) with probability \(\beta/T\). Whenever \(p_e=Tx_e\), this choice alone supplies the desired marginal \(\beta x_e\).

On the remaining edges, how much must the second law \(\nu\) supply? Its target \(y_e\) must satisfy \((\beta/T)p_e+(1-\beta/T)y_e=\beta x_e\). Solving for \(y_e\) and using \eqref{eq:capped} gives
\vspace{-0.2em}
\begin{equation}\label{eq:residual}
 y_e=\frac{\beta}{T-\beta}(Tx_e-p_e)
     =\frac{\beta x_e}{T-\beta}(T-q_{uv})_+,\qquad e=uv.
\end{equation}
Every private edge has target zero since its endpoints are free together with probability at least \(1-T>T\).

Fit \(\nu\) to \(y\) by the same program. By \eqref{eq:capped}, it attains every positive target exactly when
\vspace{-0.3em}
\begin{equation}\label{eq:need}
 \frac{y_e}{x_e}\le\Pr_\nu[u,v\text{ both free}]\qquad(e=uv,\ y_e>0).
\end{equation}

On the four-cycle all sides have the same weight by symmetry. In the limit \(\varepsilon\to0\), weight \(1/2\) would give each side rate \(3/7>T\), so the minimizer attains the target on the sides. Each vertex then has occupation \(T\), and the diagonal endpoints have joint vacancy \(c(T)\). Thus \(\nu\) must supply rate \(\beta(T-c(T))/(T-\beta)\approx0.998704\) on each diagonal (Table~\ref{tab:mixture}). Only the diagonals have positive targets, so the right side of \eqref{eq:need} tends to one.
\vspace{-1em}
\begin{table}[!htb]
\centering
\caption{Selection rates conditional on activation in the four-cycle example as \(\varepsilon\to0\). Before the first arrival, choose \(\mu\) with probability \(\beta/T\) and \(\nu\) otherwise. The bars show the weighted contributions to the common rate \(\beta=\cB\) on sides and diagonals. Values are rounded.}
\vspace{-1em}
\label{tab:mixture}
\includegraphics[width=0.9\linewidth]{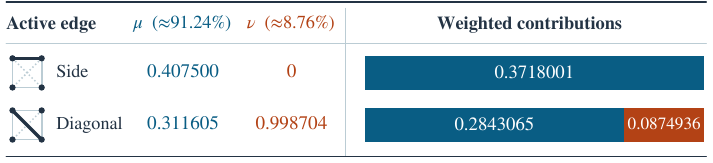}
\end{table}
\vspace{-3em}
\subsection{Shortfalls at common neighbors}
\vspace{-0.5em}
A union bound gives \(\Pr_\nu[u,v\text{ both free}]\ge1-y(u)-y(v)\). In adding the probabilities of covering \(u\) and \(v\), we count matchings that cover both twice. To estimate their probability, start with \(y(u)y(v)\) and remove the terms \(y_{ui}y_{vi}\) for edges that compete for the same neighbor. This suggests the following bound for a nonnegative edge vector \(z\).
\vspace{-0.5em}
\begin{equation}\label{eq:target-comparison}
 \Phi_{uv}(z)=1-z(u)-z(v)+\tfrac78\left(z(u)z(v)-\sum_i z_{ui}z_{vi}\right).
\end{equation}
The factor \(7/8\) accounts for dependence between distinct neighbors. We show that \(\Phi_{uv}(y)\) bounds the required rate from above and the available vacancy from below.

\begin{lemma}\label{lem:joint}
For the targets \(y\) in \eqref{eq:residual}, \(y(v)\le1\) at every vertex. For every edge \(e=uv\) with \(y_e>0\),
\[
 y_e/x_e<\Phi_{uv}(y).
\]
\end{lemma}

\begin{lemma}\label{lem:second}
Consider a product law with weights \(w\), marginals \(p\) and joint vacancies \(q_{uv}\). If \(w(v)\le1\) for every vertex, then for any \(z\ge p\) with \(z(v)\le1\) for all \(v\), we have \(q_{uv}\ge\Phi_{uv}(z)\) for all distinct \(u,v\).
\end{lemma}

\begin{proof}[Theorem~\ref{thm:main-algo}]
Under \(\nu\), the weights are at most \(x\) and the marginals are at most \(y\). By Lemma~\ref{lem:joint}, \(y(v)\le1\), so Lemma~\ref{lem:second} applies to \(\nu\) with \(z=y\). For \(e=uv\) with \(y_e>0\),
\begin{equation}\label{eq:residual-slack}
  \underbrace{\dfrac{y_e}{x_e}}_{\text{Required rate}}
  \quad\overset{\text{\hyperref[lem:joint]{Lemma~\ref*{lem:joint}}}}{<}\quad
  \underbrace{\vphantom{\dfrac{y_e}{x_e}}\Phi_{uv}(y)}_{\text{Shared bound}}
  \quad\overset{\text{\hyperref[lem:second]{Lemma~\ref*{lem:second}}}}{\le}\quad
  \underbrace{\vphantom{\dfrac{y_e}{x_e}}\Pr\nolimits_\nu[u,v\text{ both free}]}_{\text{Joint vacancy}} .
\end{equation}
Thus \(\nu\) attains all targets. Choosing the law once before the first arrival and using it throughout gives marginal \(\beta x_e\) on each original edge.

To remove a private edge \(e\), divide all other weights at its original endpoint by \(1+w_e\). This sums over the two choices for that edge when the endpoint is free. Split the merged weights as in Sect.~\ref{sec:model}. Both resulting laws satisfy \eqref{eq:cap}, hence so does their mixture.

To update the weight of \(uv\), we use the vacancy at \(v\) after deleting \(u\), then reverse their roles. Averaging the two proposed weights contracts the error in the log weights by a factor below \(6/7\). Appendix~\ref{app:implementation} proves the contraction, computes the required vacancies and samples exactly from the resulting rational weights. An error of \(\varepsilon x_e/3\) in each fit costs at most \(\varepsilon\) in the final rate. Taking \(\varepsilon=10^{-7}\) gives \(0.3718\). \qed
\end{proof}

\paragraph{The two vacancy estimates.}
For Lemma~\ref{lem:second}, delete \(u,v\) as in Sect.~\ref{sec:vacancy}. Two distinct neighbors are free together with probability at least \(7/8\) times the product of their vacancy probabilities. Applying this estimate when we restore the two endpoints gives the lower bound on joint vacancy (Appendix~\ref{alternating-paths}).

For fixed \(y(u),y(v)\), a larger overlap \(\sum_i y_{ui}y_{vi}\) lowers the bound on available vacancy. Lemma~\ref{lem:joint} shows that it also lowers the upper bound on the required rate. To prove it, increase the original activations continuously from zero, adjusting private edges to keep the vertex sums equal to one. At a first equality, deleting both endpoints gives a lower bound on the competition for neighbors required by their joint vacancy. Deleting one endpoint at a time gives an upper bound from the individual occupations. Some alternating paths occur in both counts. Canceling their contributions reduces the comparison to an inequality at a single neighbor. Appendix~\ref{app:arithmetic} derives this inequality and proves it by exact rational arithmetic in the Bernstein basis.

\section{An upper bound for all stationary schemes}\label{sec:upper}
The four-cycle constrains the weights of one product law. To obtain a bound that survives mixing, we use only the insertion inequality \eqref{eq:cap}. We connect many pairs of vertices so that each pair must also compete for partners outside it.

\begin{theorem}\label{thm:upper}
For activation vectors in the matching polytope, no stationary scheme can guarantee more than \(\cU\) on all simple graphs or more than \(\cM\) on all loopless multigraphs.
\end{theorem}

\subsection{A family of competing pairs}
Take \(n\) disjoint two-edge stars, with \(n\) even. Call their edges \emph{arms}. Join the two leaves of each star by a \emph{probe}, and add all \emph{cross edges} between leaves of distinct stars. For the multigraph construction split each arm equally among \(n\) parallel edges. We first analyze these stars alone.

Give each probe activation \(1/n\), each arm total activation \((1-1/n)/2\), and each cross edge activation \(1/(4n)\). To see that \(x\in P(G)\), take all probes with probability \(1/n\). Otherwise choose one arm independently and uniformly at each star, then pair the unused leaves uniformly. For a split arm choose a uniform label. For any given cross edge the inclusion probability is \((1-1/n)/(4(n-1))=1/(4n)\). Thus this random matching has marginals \(x\). The online activations remain independent.

Erase the probes from the output matching and merge the parallel arms. A probe arriving last can be accepted only if both leaves of its star are free. Thus a guarantee of \(\alpha\) requires at least \(\alpha n\) stars with both leaves free in expectation. It also requires at least \((n-1)\alpha\) selected arms and \((n-1)\alpha\) endpoints of selected cross edges in expectation. These three requirements constrain the same distribution.

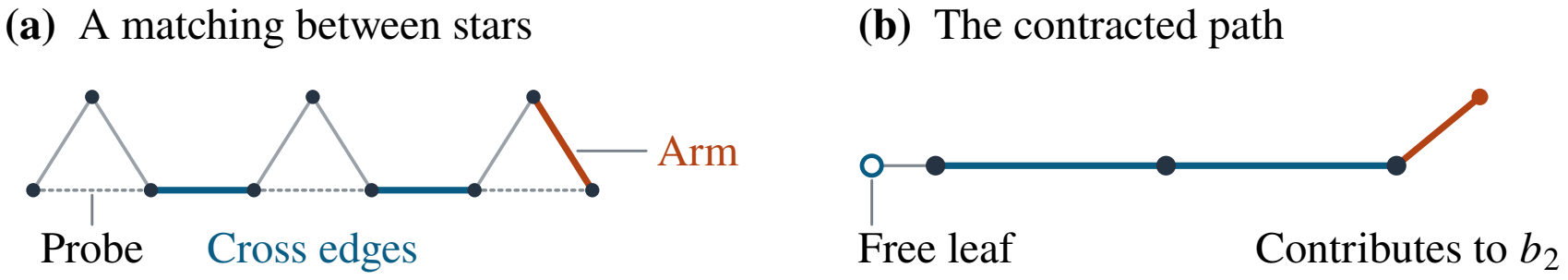
\begin{figure}[htbp]
\centering
\vspace{-1em}
\begin{tikzpicture}[x=1pt,y=1pt,font=\small,line cap=round,line join=round,
    every node/.style={inner sep=1pt}]
\definecolor{ink}{HTML}{253342}
\definecolor{sea}{HTML}{095D84}
\definecolor{rust}{HTML}{B34215}
\begin{scope}
\node[anchor=west] at (0,50) {\textbf{(a)}\enspace A matching between stars};
\foreach \x in {19,64,109} {
  \draw[ink!46,line width=.7pt] (\x-12,17)--(\x,36)--(\x+12,17);
  \draw[ink!56,densely dotted,line width=.65pt] (\x-12,17)--(\x+12,17);
}
\draw[sea,line width=1.35pt] (31,17)--(52,17) (76,17)--(97,17);
\draw[rust,line width=1.35pt] (109,36)--(121,17);
\foreach \x in {19,64,109} {
  \fill[ink] (\x,36) circle (1.45pt);
  \fill[ink] (\x-12,17) circle (1.45pt);
  \fill[ink] (\x+12,17) circle (1.45pt);
}
\draw[ink!62,line width=.55pt] (19,16)--(19,10);
\node[anchor=north] at (19,9.5) {Probe};
\node[anchor=north,sea] at (64,9.5) {Cross edges};
\draw[ink!62,line width=.55pt] (118,25)--(132,25);
\node[anchor=west,rust] at (133,25) {Arm};
\end{scope}
\begin{scope}[xshift=174pt]
\node[anchor=west] at (0,50) {\textbf{(b)}\enspace The contracted path};
\draw[sea,line width=1.35pt] (17,22)--(111,22);
\draw[rust,line width=1.35pt] (111,22)--(128,36);
\draw[ink!58,line width=.6pt] (17,22)--(4,22);
\filldraw[sea,fill=white,line width=.9pt] (4,22) circle (2pt);
\foreach \x in {17,64,111} \fill[ink] (\x,22) circle (2pt);
\fill[rust] (128,36) circle (1.7pt);
\draw[ink!62,line width=.55pt] (4,19)--(4,10);
\node[anchor=north west] at (0,9.5) {Free leaf};
\node[anchor=north east] at (146,9.5) {Contributes to \(b_2\)};
\end{scope}
\end{tikzpicture}
\vspace{-0.8em}
\caption{The selected cross edges form a path after contraction. This path has two cross edges, one selected arm and one free leaf. It contributes \(1/n\) to \(b_2\). Dotted edges are probes.}
\vspace{-3em}
\label{fig:stars}
\end{figure}
\vspace{-0.2em}
\subsection{Path counts}
\vspace{-0.3em}
Contract each star to a vertex. The selected cross edges form paths and cycles because each star has two leaves (Fig.~\ref{fig:stars}). For paths of length \(k\), let \(a_k,b_k,c_k\) be the numbers per star with zero, one and two selected arms, respectively. In particular, \(a_0\) is the fraction of stars with both leaves free, and \(c_0=0\).

The insertion bound \eqref{eq:cap} for a cross edge is \(1/(4n-1)\) in odds form. The corresponding bound for a merged arm tends to \(H=1\) for simple arms and \(H=1/2\) for split arms. For \(k=i+j+1\), every subsequential limit of the path frequencies satisfies, almost surely,
\begin{equation}\label{eq:joins}
\begin{aligned}
 a_k&\le a_i a_j/2,& b_k&\le a_i b_j/2,& c_k&\le b_i b_j/8,\\
 b_\ell&\le2H a_\ell,& 2c_\ell&\le H b_\ell&&(\ell\ge0).
\end{aligned}
\end{equation}
For example, orient a path with no arms and remove its \((i+1)\)-st edge. There are \(2na_k\) choices. In reverse, choose two paths of lengths \(i,j\) and a free end of each. There are at most \(4n^2a_i a_j\) choices. Multiplying by the odds bound and dividing by \(2n\) gives the factor \(1/2\). Orient a path with one arm toward that arm. A path with two arms has two orientations. The reverse counts are now at most \(2n^2a_i b_j\) and \(n^2b_i b_j\), respectively. To add an arm there are at most two free ends on a path with no arms and one on a path with an arm. A path with two arms permits two deletions. This gives the second line. Appendix~\ref{app:upper} justifies passage to random limits and bounds the contribution of long paths and cycles.

Taking \(i=1\) in \eqref{eq:joins} gives \(a_{k+2}\le a_1a_k/2\) and the same recurrence for \(b_k\). Thus the frequencies of short paths bound the contribution of longer ones. For instance, for \(0\le z\le1\),
\[
 \sum_{k\ge0}a_k z^k\le\frac{a_0+a_1z}{1-a_1z^2/2}.
\]
At \(z=1\) the series counts paths without arms per star, and its derivative counts their cross edges.

\subsection{Competing for a free leaf}
An unused leaf helps its probe, but it could also serve a vertex outside the stars. To make these demands compete, add three vertices per 500 stars for simple arms and one per 250 for split arms. Join each new vertex, called a \emph{terminal}, to every leaf. In the random matching defining \(x\), whenever we choose the arms, match the terminals uniformly to distinct unused leaves before pairing the remaining leaves.

\begin{figure}[!htb]
\centering \vspace{-0.5em}
\includegraphics[width=\linewidth]{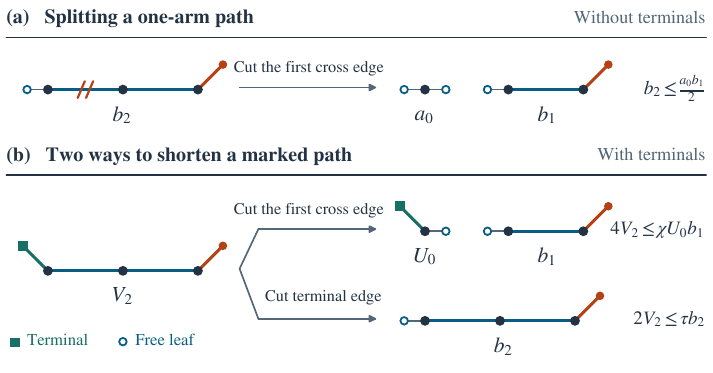}
\vspace{-1.5em}
\caption[Path deletions with and without terminals]{Path deletions and limiting frequencies. Subscripts count cross edges. (a) Cutting the first cross edge of the path in Fig.~\ref{fig:stars} gives the case \(i=0,j=1\) of \eqref{eq:joins}. (b) Both deletions bound \(V_2\). For paths with one selected terminal edge, \(U_k\) and \(V_k\) count paths per star with zero and one selected arm, respectively. With \(\varepsilon n\) terminals and \(n\) stars, \(\chi=1-\varepsilon\) and \(\tau\) is the number of unused terminals divided by \(n\). See Appendix~\ref{app:terminals}, \eqref{eq:markcut}--\eqref{eq:markdel}.}
\vspace{-0.5em}
\label{fig:path-cut}
\end{figure}

A path ending at a terminal can now be shortened in two ways (Fig.~\ref{fig:path-cut}). Removing the terminal edge frees a leaf and a terminal. Removing a cross edge splits the path, leaving a terminal on one of the shorter paths. Both operations bound the frequency of the same path.

Any weighted average of the rates on probes, arms, cross edges and terminal edges bounds the smallest rate from above. Appendix~\ref{app:terminals} chooses the weights and sums the path bounds to prove Theorem~\ref{thm:upper}. As in the proof of Lemma~\ref{lem:joint}, the final polynomial inequalities use exact rational arithmetic.

\section{Conclusion}
The four-cycle is extremal for a single product law because its side weights also determine how often the cycle is empty. A mixture can reserve some probability for the two diagonals together. The stars limit this freedom by requiring many pairs of leaves to remain available under the same law. For multigraphs this leaves the optimal stationary guarantee between \(\cB\) and \(\cM\). Does some fixed number of product laws suffice to attain it?

\paragraph{Use of generative AI.}
Generative AI tools were used to polish parts of the writing, assist with portions of the experiment code. All AI-assisted outputs were reviewed and verified by the authors, who take responsibility for final content.
\bibliographystyle{splncs04}
\bibliography{references}

@misc{ANN,
  author = {Aminian, Mohammad Reza and Niazadeh, Rad and Nuti, Pranav},
  title = {Stationary Online Contention Resolution Schemes: Theory and Applications to {Bayesian} Online Resource Allocation},
  year = {2026},
  howpublished = {arXiv:2603.21532v3},
  url = {https://arxiv.org/abs/2603.21532v3}
}

@article{FSZ,
  author = {Feldman, Moran and Svensson, Ola and Zenklusen, Rico},
  title = {Online Contention Resolution Schemes with Applications to {Bayesian} Selection Problems},
  journal = {SIAM Journal on Computing},
  volume = {50},
  number = {2},
  pages = {255--300},
  year = {2021},
  doi = {10.1137/18M1226130}
}

@inproceedings{MMG,
  author = {MacRury, Calum and Ma, Will and Grammel, Nathaniel},
  title = {On (Random-order) Online Contention Resolution Schemes for the Matching Polytope of (Bipartite) Graphs},
  booktitle = {Proceedings of the 2023 Annual {ACM-SIAM} Symposium on Discrete Algorithms ({SODA})},
  pages = {1995--2014},
  publisher = {SIAM},
  year = {2023},
  doi = {10.1137/1.9781611977554.ch76}
}

@misc{MMN,
  author = {Ma, Will and MacRury, Calum and Nuti, Pranav},
  title = {Online Matching and Contention Resolution for Edge Arrivals with Vanishing Probabilities},
  year = {2026},
  howpublished = {arXiv:2406.14506v3},
  url = {https://arxiv.org/abs/2406.14506v3}
}

@article{HL,
  author = {Heilmann, Ole J. and Lieb, Elliott H.},
  title = {Theory of Monomer-Dimer Systems},
  journal = {Communications in Mathematical Physics},
  volume = {25},
  number = {3},
  pages = {190--232},
  year = {1972},
  doi = {10.1007/BF01877590}
}

@misc{YZ,
  author       = {Yin, Yitong and Zhang, Xinyuan},
  title        = {Deterministic Approximate Counting Beyond Bounded Degree},
  howpublished = {arXiv:2611.41741v1},
  year         = {2026},
  url          = {https://arxiv.org/abs/2611.41741v1}
}
\clearpage
\appendix
\renewcommand{\theHsection}{appendix.\Alph{section}}
\section{The weights at a common neighbor}
\label{app:attachment}
\begin{proof}[Lemma~\ref{lem:attachment}]
Use the pair \(u,v\) and the graph \(H\) from Sect.~\ref{sec:vacancy}. Fix a neighbor \(i\), write \(a=w_{ui}\ge b=w_{vi}\) by symmetry, and write \(m=m_i\) for its vacancy in \(H\). If \(i\) stays free, we may only attach \(u\) or \(v\) to another vertex. Conditioning on vacancy at \(i\) leaves the law on \(H-i\), whose vacancies are \(m'_j\) as in Lemma~\ref{lem:switch}. The corresponding parts of \(A,B\) are
\[
 A'=m\sum_{j\ne i}w_{uj}m'_j,\qquad
 B'=m\sum_{j\ne i}w_{vj}m'_j.
\]
Since \(q_{iv}=q(m+A')\) and \(q_{iu}=q(m+B')\), minimality of \(q\) gives the lower bounds in
\[
 1-m\le A'\le A-am,\qquad 1-m\le B'\le B-bm.
\]
Count extensions that cover \(i\), with all probabilities divided by \(q\). When neither endpoint is covered, their weight is \(1-m\). When just one is covered it is \(A-A'+B-B'\). When both are covered, the extensions using \(ui\) or \(vi\) alone contribute \(aB'+bA'\). Thus
\begin{equation}\label{eq:load}
 d/q\ge p(i)/q\ge 1-m+A+B+(a-1)B'+(b-1)A'.
\end{equation}

\paragraph{Both weights at least one.}
If \(b\ge1\), the right side is at least \(1-m+2h\). Since \(d/q\le 2h\) by \eqref{eq:extend}, we have \(m=1\), \(A=B=h\), \(d/q=2h\) and \(h\ge2\). In particular \(i\) is isolated in \(H\) and
\[
 (a-1)(h-b)+(b-1)(h-a)=0.
\]
If \(a>1\), the first term forces \(b=h\), so \(a=b=h\). No other neighbor is used and \(C=0\). Counting all extensions gives \(1/q=1+w_{uv}+2h=1+3h\). Thus \(w_{uv}=h\), as on the triangle.

If \(a=b=1\), extensions to two neighbors involving \(i\) have weight \(2(h-1)\). Since \(C+w_{uv}=h\), we get \(h=2\) and \(w_{uv}=0\). The remaining attachments from \(u\) and \(v\) must go to the same single vertex \(j\), since any two distinct vertices are vacant together with positive probability. Then \(w_{uj}=w_{vj}=1/m_j\ge1\), and the preceding count at \(j\) forces \(m_j=1\). This is the four-cycle at the point where both branches agree.

\paragraph{Both weights at most one.}
We may now assume that every neighbor receives at least one weight below one. Suppose \(a\le1\) and \(s=a+b>h\). Substituting the upper bounds on \(A',B'\) in \eqref{eq:load} and using \(2ab\le s^2/2\) gives
\[
 d/q\ge (1-m)(1+sh)+ms(1+h-s/2).
\]
Both terms being averaged exceed \(h+h^2/2\). For the first use \(1+h^2>h+h^2/2\). For the second, the difference is \((s-h)(1-(s-h)/2)>0\), since \(s\le2\). This contradicts \eqref{eq:extend}.

\paragraph{One weight above one.}
Let \(a>1>b\). Use the upper bound on \(A'\) and collect the terms in \(B'\) to get
\begin{equation}\label{eq:high}
 d/q\ge h(1+b)+a(1-bm)+(a-1)(B'-1+m).
\end{equation}
Since \(B'\ge1-m\) and \(d/q\le2h\), we have \(a\le h\). This applies to every weight above one, so all attachment weights are at most \(h\). Also \(1+(h-1)b<h^2/2\le1+(h-1)^2\), by \eqref{eq:extend} and \(a>1\). Thus \(b<h-1\).

Suppose \(a+b>\max(h,2h-2)\). Reduce \(a\) in the right side of \eqref{eq:high} to the threshold \(a_0=\max(h,2h-2)-b>1\). The right side decreases strictly. Subtracting the upper bound on \(d/q\) in \eqref{eq:extend} gives
\[
 0>F+(a_0-1)(B'-1+m),\qquad
 F=hb+a_0(1-bm)-\min(h^2/2,h).
\]
We first deduce that \(i\) is likely to be vacant in \(H\). Indeed,
\[
 F-b[1-(2-b)m]=
 \begin{cases}
 (2-h)[h/2-b(1-m)],&h\le2,\\
 (h-2)(1+b-2bm),&h\ge2 .
 \end{cases}
\]
Both expressions are nonnegative since \(b\le\min(h/2,1)\). As \(F<0\), we obtain \(m>1/(2-b)\ge\max(1/2,b)\).

This high vacancy forces a large contribution from \(B'\). The incident weight at \(i\) in \(H\) is \(L_i\le d/q-a-b\le h\). Since \(w_{vj}\le h\), Lemma~\ref{lem:switch} gives
\[
 B'\ge m(B-mb-h\delta_i)\ge m^2(h-b)+(1-m)^2.
\]
Hence \(B'-1+m\ge m(2m-1)\ge b(2m-1)\), using \(h-b>1\). This contradicts the strict inequality above, because
\[
 F+(a_0-1)b(2m-1)=b^2(1-m)+
 \begin{cases}
 (2-h)(h/2-bm),& h\le2,\\
 (h-2)[1+b(2m-1)],& h\ge2
 \end{cases}
 \ \ge0 .
\tag*{\qed}
\]
\end{proof}

\section{Joint occupation and the shortfalls of the first law}\label{app:arithmetic}
The comparison in \eqref{eq:residual-slack} has two parts. We first bound the joint vacancy available in the second law. The harder part is to bound how much the first law leaves for it to supply. Both arguments count extensions of matchings after deleting two vertices. Throughout, parallel edges have been merged and missing edges have weight zero.

\subsection{Alternating paths and the second law}\label{alternating-paths}

In any induced subgraph with the inherited weights, let \(m_i\) denote the vacancy of \(i\). The incident weight sums are at most one, so \(m_i\ge1/2\) by vertex deletion. We measure dependence by
\[
 W_{ij}=1-\frac{\Pr[i,j\text{ both free}]}{m_i m_j}\quad (i\ne j),
 \qquad W_{ii}=1 .
\]
The diagonal convention records that two edges cannot use the same neighbor. In two independent matchings, let \(E_{ij}\) and \(O_{ij}\) be the probabilities that only the first covers \(i\) and that the alternating path from \(i\) ends at \(j\) after an even or odd number of edges, respectively. Both probabilities are symmetric in \(i,j\). Reverse the path and, for even length, swap the two matchings along it. As in Lemma~\ref{lem:switch},
\begin{equation}\label{eq:path-sign}
 m_i m_j W_{ij}=E_{ij}-O_{ij}\qquad(i\ne j).
\end{equation}
Indeed, on the event that only the first matching covers \(i\), subtract the second vacancy indicator at \(j\) from the first. The unconditional expectation, counting zero off the event, is \(m_im_j W_{ij}\). Switching any other component containing \(j\) cancels its contribution, even with the first partner of \(i\) specified. On the path from \(i\), only the opposite endpoint contributes, positively for even length and negatively for odd length.

The probabilities \(E_{ij}\) use two unconditioned matchings. Conditioning the second to leave \(i\) free as in Lemma~\ref{lem:switch} gives \(\sum_{j\ne i} E_{ij}=m_i\delta_i\). Since the two parities have total mass \(m_i(1-m_i)\), \eqref{eq:path-sign} gives
\[
 \sum_{j\ne i}O_{ij}=m_i(1-m_i-\delta_i),\quad
 \sum_{j\ne i}m_j(W_{ij})_+\le\delta_i,\quad
 \sum_{j\ne i}m_j|W_{ij}|\le1-m_i.
\]
As in Lemma~\ref{lem:switch}, \(L_i\) sums the weights incident to \(i\) in the current graph and \(m'_j\) is the vacancy after deleting \(i\). Using \(m'_j\ge1/2\) in that proof gives, for \(L_i>0\),
\begin{equation}\label{eq:even-mass}
 \delta_i\le m_i\sum_j w_{ij}m'_j(1-m'_j)
 \le (1-m_i)\min\left\{\frac12,1-\frac{1-m_i}{m_iL_i}\right\}.
\end{equation}
In particular \(\delta_i\le m_i L_i-(1-m_i)\), also when \(L_i=0\).

\paragraph{Competition for neighbors.}
Fix \(u,v\), and write \(q=q_{uv}\) for their joint vacancy in the original graph. In \(G-\{u,v\}\), let \(A_i=m_iw_{ui}\) and \(B_i=m_iw_{vi}\) be the expected weights for attaching \(u\) and \(v\) through \(i\). Write \(\mathbf A,\mathbf B\) for the two vectors and \(z_i=A_i+B_i\) for the total weight at \(i\). The probabilities of covering only \(u\) or only \(v\) through \(i\) are \(qA_i\) and \(qB_i\). Consequently
\[
 1-p(u)=q\Big(1+\sum_i B_i\Big),\qquad
 1-p(v)=q\Big(1+\sum_i A_i\Big).
\]
An extension through distinct \(i,j\) has probability \(qA_i B_j(1-W_{ij})\). Summing all extensions, including \(uv\), and expanding the product of the two vacancies gives
\begin{equation}\label{eq:competition}
 (1-p(u))(1-p(v))-q+qp_{uv}=q^2 \mathbf A^\top W\mathbf B .
\end{equation}

\begin{proof}[Lemma~\ref{lem:second}]
We first use \eqref{eq:competition} for any product law with incident weight sums at most one. Since \(m'_j(1-m'_j)\le1/4\), \eqref{eq:even-mass} gives
\(\delta_i/m_i\le L_i/4\le(1-z_i/m_i)/4\le(1-z_i)/4\).
Discard odd paths in \eqref{eq:path-sign} and apply \(2ab\le a^2+b^2\) to \(w_{ui}w_{vj}\) on even paths. Then
\[
 \mathbf A^\top W\mathbf B\le\sum_i\left[A_i B_i+\frac{1-z_i}{8}(A_i^2+B_i^2)\right]
 \le\frac14\sum_i z_i .
\]
The summand is \([z_i^2(5-z_i)-(3+z_i)(A_i-B_i)^2]/16\le z_i/4\) for \(0\le z_i\le1\). Each of \(\sum_i A_i,\sum_i B_i\) is at most one, so \(2\sum_i z_i\le(1+\sum_i A_i)(1+\sum_i B_i)\). Equation~\eqref{eq:competition} gives \(q\ge7(1-p(u))(1-p(v))/8\).

Apply the same ratio to pairs of distinct neighbors in the graph with \(u,v\) deleted. If \(C\) is the probability that both \(u,v\) are covered, the masses of extensions covering only one endpoint sum to \(p(u)-C\) and \(p(v)-C\). For distinct neighbors the joint vacancy is at least \(7m_i m_j/8\). The excluded products at the same neighbor satisfy \(q^2 A_iB_i\le p_{ui}p_{vi}\). Thus
\[
 q C\ge \tfrac78\left[(p(u)-C)(p(v)-C)-\sum_{i\ne u,v}p_{ui}p_{vi}\right].
\]
Using \(p(u)+p(v)=1+C-q\) gives
\((7+q)C\ge7(p(u)p(v)-\sum_{i\ne u,v}p_{ui}p_{vi})\).
The difference in parentheses is nonnegative and \(7+q\le8\).

Since \(q=1-p(u)-p(v)+C\), we have \(q\ge \Phi_{uv}(p)\). Increasing \(p\) to \(z\) coordinate by coordinate can only decrease this bound. Indeed, for a vector \(y\) between \(p\) and \(z\), the derivative of \(\Phi_{uv}(y)\) in \(y_{ui}\), \(i\ne v\), is \(-1+\tfrac78(y(v)-y_{vi})\in[-1,0]\). The derivative in \(y_{uv}\) lies in \([-2,0]\), since both vertex sums are at most one. These bounds also control rounding in Appendix~\ref{app:implementation}. \qed
\end{proof}

\subsection{Occupation probabilities in the first law}\label{app:contact}

Return to the first law \(\mu\). The shortfall on each edge and the total at an original vertex are
\[
 \Delta_e=Tx_e-p_e,\qquad \Delta(v)=T-p(v).
\]
By \eqref{eq:residual}, \(y=\kappa\Delta\), where \(\kappa=\beta/(T-\beta)\) is the ratio of the two mixing probabilities. For a pair \(u,v\), let \(\Omega=\sum_i\Delta_{ui}\Delta_{vi}\) measure overlap at common neighbors. For all distinct original vertices we will prove
\begin{equation}\label{eq:joint-strong}
 \Pr_\mu[u,v\text{ both covered}]>r-\xi\big(\Delta(u)\Delta(v)-\Omega\big),
 \quad r=3T-1-1/\kappa,\quad \xi=8.5 .
\end{equation}
To see why this suffices, use \(q_{uv}=1-p(u)-p(v)+\Pr_\mu[u,v\text{ both covered}]\). On any edge with \(y_e>0\), \eqref{eq:joint-strong} gives
\[
 \frac{y_e}{x_e}=\kappa(T-q_{uv})
 <1-y(u)-y(v)+\frac{\xi}{\kappa}\left(y(u)y(v)-\sum_i y_{ui}y_{vi}\right)
 \le \Phi_{uv}(y).
\]
The last inequality uses \(\xi/\kappa<7/8\) and the nonnegativity of all products. We also need \(y(v)\le1\). This follows from the lower bound \(p(v)\ge d_0=0.372\) proved next, since \(\kappa(T-d_0)<1\) and private edges have zero shortfall.

\paragraph{A lower bound on occupation.}
Let \(F_u=1-p(u)\) be the vacancy of \(u\) and \(f=1-T\) its uniform lower bound. We estimate the excess \(p(u)-F_u f\) by conditioning on the partner of \(u\).

In \(G-u\) denote vacancies by \(h_i\) and use \(W'\) for the dependence matrix. This gives
\[
 q_{ui}=F_u h_i,\qquad
 1-p(i)=h_i\Big(1-\sum_j W'_{ij}p_{uj}\Big).
\]
Indeed the vacancy of \(i\) given \(uj\) is \(h_i(1-W'_{ij})\), including zero for \(j=i\). Call \(ui\) \emph{capped} when \(q_{ui}\le T\), so that \(w_{ui}=x_{ui}\) by \eqref{eq:capped}. Otherwise call \(ui\) \emph{uncapped}, so that \(p_{ui}=Tx_{ui}\). The excess \(p(u)-F_u f\) is the sum over incident edges of
\begin{equation}\label{eq:first-one}
 p_{ui}-F_u f x_{ui}=
 \begin{cases}
 p_{ui}\sum_j W'_{ij}p_{uj}+F_u x_{ui}(T-p(i)), &ui\text{ capped},\\
 p_{ui}(1-F_u f/T), &ui\text{ uncapped}.
 \end{cases}
\end{equation}
Here \(\sum_i x_{ui}=1\) justifies summing the left side, and \(p_{ui}=F_u h_i x_{ui}\) gives the capped case.

Since \(h_i\ge1/2\), we have \(p(u)\ge\min(F_u/2,T)\) and \(F_u\le2/3\). In \eqref{eq:first-one}, a pair \(i,j\) occurs twice if both edges are capped and once if only \(ui\) is capped. Bound the negative terms by applying \(2ab\le a^2+b^2\) and \(ab\le a^2+b^2/4\), respectively, to the weights \(a=w_{ui}, b=w_{uj}\). The common multiplier is \(F_u^2h_i h_j(-W'_{ij})_+\). By the absolute row bound on \(W'\), the diagonal on a capped edge then leaves at least
\[
 p_{ui}^2-F_u^2w_{ui}^2h_i(1-h_i)
 =p_{ui}^2(2-1/h_i)\ge0.
\]
An uncapped edge contributes at least \(p_{ui}[1-F_u f/T-p_{ui}(1/h_i-1)/4]\).
Since \(p_{ui}\le T\) and \(h_i>T/F_u\) there, writing \(X\) for the total activation of uncapped edges gives
\[
 p(u)\ge (1-X)F_u f+X[T-T(F_u-T)/4].
\]
Since \(f/(1+f)>d_0\) and \(T-T(2/3-T)/4>d_0\), both entries of the convex combination would exceed \(p(u)\) if \(p(u)<d_0\).

\paragraph{The first pair to reach equality.}
Scale all original activations continuously from zero, adjusting the private edges to keep the original vertex loads equal to one. By \eqref{eq:capped} one may minimize over the fixed box of ratios \(w_e/x_e\in[T,1]\). After dropping constants the objective extends continuously to \(x_e=0\), where every ratio gives weight zero. Compactness and uniqueness of the fitted weights give continuity.

Initially original vertices are covered independently with probability \(T\), and \(T^2>r\). If \eqref{eq:joint-strong} fails, consider the first equality over all pairs. At that time the weak inequality holds for every original pair \(i,j\), so
\begin{equation}\label{eq:at-contact}
 q_{ij}\ge q_{\min}+\Delta(i)+(1-\xi \Delta(i))\Delta(j),
 \qquad q_{\min}=1-2T+r=T-1/\kappa .
\end{equation}
Here \(1-\xi \Delta(i)>0\) by \(\Delta(i)\le T-d_0\). Fix a pair \(u,v\) attaining equality in \eqref{eq:joint-strong}. From now on \(q=q_{uv}\) and \(\Omega\) refer to this pair. Their mean occupation \(d\) and half difference \(\tau\) will determine our estimates,
\[
 d=(p(u)+p(v))/2,\qquad \tau=(p(u)-p(v))/2.
\]
The two extremes of shortfall overlap give bounds for the joint vacancy,
\[
 q_+=1-2d+r,\qquad q_-=q_+-\xi \Delta(u) \Delta(v),\qquad
 q=q_-+\xi\Omega.
\]
Thus \(0<q_{\min}\le q_-\le q\le q_+\le q_{\max}=1-2d_0+r<T\). In particular \(p_{uv}=x_{uv}q\). We also have a uniform bound on individual weights. Since selecting \(ij\) covers both ends,
\[
 w_{ij}\le\frac{p_{ij}}{1-2T+p_{ij}}\le T/f\le\rho,\qquad \rho=0.688 .
\]

\subsection{Two expressions for competition between endpoints}\label{app:extension}

Return to \(G-\{u,v\}\). In \eqref{eq:competition}, the contributions of distinct neighbors can have either sign. To separate them, write the contribution at \(i\) as a function of joint vacancy \(s\),
\[
 Q_i(s)=s^2\left[A_iB_i+\frac{\delta_i}{2m_i}(A_i^2+B_i^2)\right].
\]
The first term is competition for \(i\) itself. The second comes from writing \(2ab=a^2+b^2-(a-b)^2\) on even paths. Retain both the odd paths and the subtracted squares,
\[
 R=q^2\sum_{i\ne j}w_{ui}w_{vj}O_{ij},
 \qquad
 S=\frac{q^2}{2}\sum_{i\ne j}E_{ij}(w_{ui}-w_{vj})^2 .
\]
Both sums count ordered pairs. Write \(D=F_uF_v-q_-\) for the competition required at zero overlap in the absence of the direct edge. Since \(D=p(u)p(v)-r+\xi \Delta(u) \Delta(v)\) and \(d_0^2>r\), we have \(D>0\). The extension probabilities and \eqref{eq:competition} give
\begin{equation}\label{eq:two-extensions}
 \begin{aligned}
 q\sum_i z_i&=2(1-d-q),\\
 \sum_i Q_i(q)&=D-\xi\Omega+qp_{uv}+R+S .
 \end{aligned}
\end{equation}

\paragraph{The comparison.}
We give slightly more weight to the endpoint with smaller occupation. With \(\omega_u=1/2-9\tau,\ \omega_v=1/2+9\tau\), the available excess is
\[
 H=\omega_u(p(u)-F_u f)+\omega_v(p(v)-F_v f)
  =d-(1-d)f-18(1+f)\tau^2.
\]
Both weights are positive since \(18|\tau|\le9(T-d_0)<1\). Each neighbor forces some excess \(C_i(q)\) at the endpoints. Overlapping shortfalls force an additional \(\Lambda\Omega\). We derive these bounds in Appendices~\ref{app:local}--\ref{app:direct}, allowing the same three corrections as in \eqref{eq:two-extensions} multiplied by a common slope \(K\). The required bound is
\begin{equation}\label{eq:joint-upper}
 \sum_i C_i(q)+\Lambda\Omega
 \le H+K(qp_{uv}+R+S).
\end{equation}
Subtracting \(K\) times \eqref{eq:two-extensions} cancels all three corrections,
\begin{equation}\label{eq:excess-comparison}
 \sum_i [C_i(q)-KQ_i(q)]
 \le H-KD-(\Lambda-\xi K)\Omega.
\end{equation}

\subsection{Reduction to one neighbor}\label{app:summation}

Suppose a single neighbor supplies at most \(M\) units of competition. If \(D>M\), the other neighbors must make up the shortfall, up to the overlap correction. Accordingly we use a larger slope \(N>K\) for the first \((D-M)_+\) units at each neighbor. We prove
\begin{equation}\label{eq:local-bound}
 Q_i(q)\le M,\qquad
 C_i(q)-KQ_i(q)
 \ge (N-K)\min\{Q_i(q),(D-M)_+\}.
\end{equation}
The functions \(K,N,M\) depend only on \(d,\tau\). Appendix~\ref{app:weights} gives their coefficients.

For \(D>M\), put \(t=D-M\). If two or more terms \(Q_i(q)\) exceed \(t\), truncating them at \(t\) leaves a sum of at least \(2t\). Otherwise truncation loses at most \((M-t)_+\), so \eqref{eq:two-extensions} gives a sum of at least
\(D-\xi\Omega-(M-t)_+=\min\{D,2t\}-\xi\Omega\).
For \(D\le M\) we use the trivial lower bound zero.

Summing \eqref{eq:local-bound} therefore contradicts \eqref{eq:excess-comparison} as soon as
\begin{equation}\label{eq:joint-budget}
 KD+(N-K)\min\{D,2(D-M)_+\}>H-\Omega(\Lambda-\xi N).
\end{equation}
It remains to prove \eqref{eq:joint-upper} by counting paths in the graphs with one endpoint deleted. The local estimate \eqref{eq:local-bound} then follows from the occupation constraint at the neighbor.

\subsection{Separating the paths shared by the two deletions}\label{app:one-endpoint}

Recall that \(h_i\) is the vacancy of \(i\) in \(G-u\). Extending at \(v\) gives
\[
 F_uh_i=qm_i\left[1+\sum_j B_j(1-W_{ij})\right]
       =m_i\big[F_u-q(W\mathbf B)_i\big].
\]
Since \(B_j\le\rho m_j\), the positive row bound yields a lower estimate using only data at \(i\),
\begin{equation}\label{eq:single-vacancy}
 \frac{q_{ui}}{m_i}\ge \ell_{ui}(q),\qquad
 \ell_{ui}(s)=F_u-s(B_i+\rho\delta_i).
\end{equation}
Exchanging \(u\) and \(v\) swaps the vectors \(\mathbf A,\mathbf B\) and gives the bound on \(q_{vi}/m_i\).

\paragraph{Paths counted in both graphs.}
Draw two independent matchings of \(G-u\). Both leave \(v\) free with probability \(h_v^2=(q/F_u)^2\). Conditional on this event, the two matchings have the law on \(G-\{u,v\}\) used in \eqref{eq:two-extensions}. Thus a path counted by \(O_{ij}\) in the smaller graph contributes \(h_v^2O_{ij}\) in the larger graph. The same relation holds for even paths.

For distinct \(i,j\) outside \(\{u,v\}\), remove these shared paths from the signed identity \eqref{eq:path-sign}. The positive part of the excess of odd over even paths is
\[
 \mathcal L_{ij}=\big[-h_i h_j W'_{ij}-h_v^2(O_{ij}-E_{ij})\big]_+ .
\]
It is at most the probability of an odd path outside the shared event. In particular,
\[
 -h_i h_j W'_{ij}\le h_v^2(O_{ij}-E_{ij})+\mathcal L_{ij}.
\]
In \eqref{eq:first-one} the multiplier of the signed bound is \(F_u^2w_{ui}w_{uj}\) for each capped edge among \(ui,uj\). We handle the column \(j=v\) in Appendix~\ref{app:direct}.

For two capped edges apply \(2w_{ui}w_{uj}\le w_{ui}^2+w_{uj}^2\) to the loss on the complement. For uncapped \(ui\) and capped \(uj\), split that loss into \(X_{ij}+Y_{ij}\). We will bound the \(X_{ij}\) terms by a multiple of \(R\) and use
\[
 w_{ui}w_{uj}Y_{ij}
 \le (w_{ui}^2/4+w_{uj}^2)Y_{ij}.
\]
The next two estimates sum the coefficients of these squares.

\paragraph{Capped edges.}
The loss multiplying \(F_u^2w_{ui}^2\) is bounded by
\begin{equation}\label{eq:capped-row}
 \sum_{j\ne i,v} \mathcal L_{ij}
 \le h_i(1-h_i)-h_v^2m_i(1-m_i)
     -h_i h_v\left(\frac{F_u m_i}{q_{ui}}-1\right).
\end{equation}
In fact \(h_i(1-h_i)\) counts both parities. The shared paths and the odd paths ending at \(v\) are disjoint. The latter have mass at least \(-h_i h_v W'_{iv}\), where \(h_v=q/F_u\) and \(W'_{iv}=1-F_um_i/q_{ui}\) by conditioning on vacancy at \(v\).

\paragraph{Uncapped edges.}
For uncapped \(ui\) we need a sharper estimate. Separate the paths whose first edge is \(iv\), which is selected in \(G-u\) with probability \(s_i=qB_i/F_u\). Fix \(i\). Write \(E'_j,O'_j\) for the probabilities of an even or odd path from \(i\) to \(j\) whose first edge is different from \(iv\). Conditional on the first matching using \(iv\) and the second leaving \(i\) vacant, the two respective vacancy probabilities at \(j\) are \(m_j(1-W_{ij})\) and \(h_j(1-W'_{ij})\). The signed identity with specified first partner gives
\[
 h_i h_j W'_{ij}
 =h_i s_i[m_j(1-W_{ij})-h_j(1-W'_{ij})]+E'_j-O'_j.
\]
Move the term containing \(W'_{ij}\) to the left and use \(m_j-h_j=qm_j(W\mathbf B)_j/F_u\). The remaining negative term depends on all entries of \(\mathbf B\). To bound it, set
\[
 X_{ij}=\min\left\{ \mathcal L_{ij},
 \frac{s_i h_i m_j q (-(W\mathbf B)_j)_+}{F_u(1-s_i)}\right\},
 \qquad Y_{ij}= \mathcal L_{ij}-X_{ij}.
\]
The remaining loss satisfies
\[
 (1-s_i)Y_{ij}
 \le s_i h_i E_{ij}/m_i+O'_j-(1-s_i)h_v^2O_{ij}.
\]
Indeed \(m_i m_j W_{ij}\le E_{ij}\), and \(E'_j\ge h_v^2E_{ij}\) absorbs the term \((1-s_i)h_v^2E_{ij}\). The right side is nonnegative because \(O'_j\ge h_v^2O_{ij}\). We may therefore sum it over all \(j\ne i,v\). The first partner is different from \(v\) on the shared event, so
\(\sum_{j\ne i,v}O'_j\le h_i(1-h_i-s_i)-h_v^2m_i\delta_i\). We obtain
\begin{equation}\label{eq:uncapped-row}
 \sum_{\substack{j\ne v\\uj\ {\rm capped}}}Y_{ij}
 \le h_i\frac{1-h_i-s_i+s_i\delta_i}{1-s_i}
       -h_v^2 m_i\left(1-m_i+\frac{s_i\delta_i}{1-s_i}\right).
\end{equation}

For a fixed neighbor \(i\), we omit the index \(i\) on the weights \(A_i,B_i\), their sum \(z_i\), its vacancy \(m_i\) and its even-path contribution \(\delta_i\). The absolute row bound gives \(q_{ui}/m\le F_u-qB+\rho q(1-m)\).
Since \(q_{ui}>T>\rho q\), the upper estimate gives \(F_u-qB>T\). Equation~\eqref{eq:single-vacancy} now bounds the fraction in \eqref{eq:uncapped-row} by
\[
 \frac{F_u-q_{ui}-qB+qB\delta}{F_u-qB}
 \le 1-m+\frac{q(m\rho+B)\delta}{T}.
\]

\paragraph{Products involving both edge types.}
From the definition of \(X_{ij}\), summing over uncapped \(ui\) and capped \(uj\) with \(j\ne v\) gives
\[
 \begin{aligned}
 \sum_{i,j} F_u^2w_{ui}w_{uj}X_{ij}
 &\le q^2\left(\sum_{i:\,ui\ {\rm uncapped}}
       \frac{p_{ui}B_i}{F_u-qB_i}\right)\sum_j A_j(-(W\mathbf B)_j)_+\\
 &\le R\sum_i z_i/4\le \zeta R,\qquad
 \zeta=\frac{1-d-q_-}{2q_-}.
 \end{aligned}
\]
For the second line, odd paths bound \(q^2\sum_j A_j(-(W\mathbf B)_j)_+\) by \(R\). On an uncapped edge, \(q_{ui}/[m(F_u-qB)]\le 2-m\le2-z\), so the other sum has terms at most \(AB(2-z)\le z/4\). The last inequality follows from \eqref{eq:two-extensions}. At endpoint \(v\), symmetry of \(O\) gives the same \(R\).

\subsection{Contributions from individual edges}\label{app:local}

After subtracting the square losses from \eqref{eq:first-one}, denote the part depending only on neighbor \(i\) by \(C_{ui}(s)\). We use \(s=q\) here and later vary \(s\) up to \(q_+\) while keeping the actual edge types.

\paragraph{Uncapped edges.}
Subtracting \(F_u^2w_{ui}^2/4\) times the bound \eqref{eq:uncapped-row} leaves at least \(C_{ui}(q)+q^2w_{ui}^2m_i(1-m_i)/4\), where
\begin{equation}\label{eq:uncapped-bound}
 C_{ui}(s)= A\ell_{ui}(s)\left[1-\frac{F_u f}{T}-\frac{AF_u}{4m}
 \left(1-m+\frac{s(m\rho+B)\delta}{T}\right)\right].
\end{equation}
Indeed \(p_{ui}=Aq_{ui}/m\), and \eqref{eq:single-vacancy} allows the replacement of \(q_{ui}/m\) by \(\ell_{ui}(q)\) since the bracket is positive. For all \(s\le q_{\max}\) in our range, \(A,B\le\rho m\) and \(\delta\le(1-m)/2\) bound the last deduction in the bracket by
\[
 \frac{\rho(1-d_0)}8\left(1+\frac{\rho q_{\max}}{2T}\right)
 <1-\frac{(1-d_0)f}{T}.
\]
Here \((1-m)(1+m\rho q_{\max}/T)\) decreases for \(m\ge1/2\).

\paragraph{Capped edges.}
Now \(x_{ui}=w_{ui}=A/m\) and \(\Delta_{ui}=x_{ui}(T-q_{ui})\). In \eqref{eq:first-one}, use \(T-p(i)\ge\Delta_{ui}+\Delta_{vi}\), valid also at a private leaf since both shortfalls vanish. Keep \(F_u x_{ui}\Delta_{vi}\) for the overlap estimate below. Subtract the loss in \eqref{eq:capped-row} times \(F_u^2 x_{ui}^2\) from \(p_{ui}^2+F_ux_{ui}\Delta_{ui}\). Using \(F_u h_i=q_{ui}\) and \(F_u h_v=q\), the result is
\[
 \begin{aligned}
 &x_{ui}^2[2q_{ui}^2-(F_u+q)q_{ui}+qF_um+F_u(T-q_{ui})]\\
 &\hspace{20mm}{}+q^2 x_{ui}^2m(1-m).
 \end{aligned}
\]
We retain \(q^2x_{ui}^2m(1-m-\delta)\) for the shared odd paths and include
\(q^2x_{ui}^2m\delta\ge x_{ui}^2 q_{\min}^2m\delta\) in the local bound.

To eliminate \(q_{ui}\), expand the quadratic at \(T\), keeping the square \(2\Delta_{ui}^2\). We can also keep a fraction of the nonnegative linear term in \(T-q_{ui}\). Choose \(c=0.982-(2m-1)^4\) and put
\[
 \begin{aligned}
 C_{ui}(s)=\frac{A^2}{m^2}\big[& msF_u+(4T-(1+c)F_u-s)m\ell_{ui}(s)\\
                             &+(cF_u-2T)T+q_{\min}^2 m\delta\big].
 \end{aligned}
\]
Indeed the expression above, after removing \(q^2x_{ui}^2m(1-m-\delta)\), exceeds \(C_{ui}(q)+2\Delta_{ui}^2\) by at least
\[
 x_{ui}^2\big[(4T-(1+c)F_u-q)(q_{ui}-m\ell_{ui}(q))
       +(1-c)F_u(T-q_{ui})\big]\ge0 ,
\]
since \(4T-(1+0.982)(1-d_0)-q_{\max}>0\). For \(C_{vi}\) interchange \(u,v\) and \(A,B\) in the appropriate case.

\subsection{Combining the shared odd and even paths}\label{app:combine}

With weights \(\omega_u,\omega_v\), the shared odd paths decrease the lower bound on \(H\) and the shared even paths increase it. We treat the two signs separately.

\paragraph{Odd paths.}
Let \(\widetilde w_{ui}\) equal \(w_{ui}\) for a capped edge and \(w_{ui}/2\) for an uncapped edge, and use the same convention at \(v\). The loss for \(i,j\) at \(u\) is at most \(2q^2 O_{ij}\widetilde w_{ui}\widetilde w_{uj}\) by the multiplicities in \eqref{eq:first-one}. In both cases the retained term at \(i\) is \(q^2\widetilde w_{ui}^2m_i(1-m_i-\delta_i)\).

Take \(\gamma=0.205\). Since \(\gamma\le2\sqrt{\omega_u\omega_v}\), the quadratic form
\[
 (x,y)\longmapsto\omega_u x^2+\omega_v y^2-\gamma xy
\]
is positive semidefinite. Apply it to
\((\widetilde w_{ui}-\widetilde w_{uj},
  \widetilde w_{vi}-\widetilde w_{vj})\)
and sum with weights \(q^2 O_{ij}\) over unordered pairs. The pure squares are the retained odd terms, and the products across distinct neighbors cost at most \(\gamma R\) since \(\widetilde w\le w\). The remaining products at the same neighbor contribute
\(\gamma q^2m_i(1-m_i-\delta_i)\widetilde w_{ui}\widetilde w_{vi}\).
On an uncapped edge \(ui\), \eqref{eq:uncapped-bound} also leaves the even contribution \(q^2w_{ui}^2m\delta/4\), before weighting by \(\omega_u\).

\paragraph{Even paths.}
Only capped edges contribute a signed path term in \eqref{eq:first-one}. Set \(\omega_{ui}=\omega_u\) if \(ui\) is capped and \(\omega_{ui}=0\) otherwise. Use the same convention at \(v\). On an unordered pair, the shared even paths contribute \(q^2 E_{ij}\) times
\[
 (\omega_{ui}+\omega_{uj})w_{ui}w_{uj}
 +(\omega_{vi}+\omega_{vj})w_{vi}w_{vj}.
\]
We want products at the same neighbor. Subtract
\(\sum_{k\in\{i,j\}}(\omega_{uk}+\omega_{vk})w_{uk}w_{vk}\)
from this coefficient. The difference is
\[
 \begin{aligned}
 &(w_{vi}-w_{uj})(\omega_{vj}w_{vj}-\omega_{ui}w_{ui})\\
 &\quad+(w_{ui}-w_{vj})(\omega_{uj}w_{uj}-\omega_{vi}w_{vi}).
 \end{aligned}
\]
The first factors are precisely the two differences squared in \(S\).

Choose \(\sigma=0.65+1650(d-0.396)^2\). We verify \(2\sigma K>1\) below. For each product use \(Kx^2/2+xy\ge-y^2/(2K)\ge-\sigma y^2\) and bound the square of a difference of two nonnegative terms by the sum of their squares. The resulting lower bound can have either sign. We therefore replace \(q^2\) by \(q_{\min}^2\) in the original nonnegative even contributions and in \(KS\) \emph{before} completing the squares. Summing over pairs leaves at least the sum over \(i\) of
\[
 \frac{q_{\min}^2\delta}{m}
 \big[(\omega_{ui}+\omega_{vi})AB-\sigma(\omega_{ui}^2A^2+\omega_{vi}^2B^2)\big].
\]

\paragraph{The contribution of one neighbor.}
Define \(C_i(s)\) by adding the contributions from the shared paths to the weighted sum of the individual edge terms. In the following table, the last two columns give the coefficients of \(\gamma(1-m-\delta)\) and \(\delta\), respectively, in
\begin{equation}\label{eq:local-total}
 \frac{m}{q_{\min}^2}\big[C_i(s)-\omega_u C_{ui}(s)-\omega_v C_{vi}(s)\big].
\end{equation}
\[
\begin{array}{@{}lcc@{}}
 \toprule
 \text{Capped edges}\quad&\text{Odd paths}\quad&\text{Even paths}\\
 \midrule
 ui,vi& AB & AB-\sigma(\omega_u^2 A^2+\omega_v^2 B^2)\\
 vi& AB/2 &\omega_v AB-\sigma\omega_v^2 B^2+\omega_u A^2/4\\
 \text{neither}& AB/4 &(\omega_u A^2+\omega_v B^2)/4\\
 \bottomrule
\end{array}
\]
Each uncapped edge halves the odd-path product and adds its share of the even-path squares. If only \(ui\) is capped, interchange \(u,v\) and \(A,B\).

\subsection{Overlap and the direct edge}\label{app:direct}

\paragraph{Overlap.}
Only capped edges can have a positive shortfall. The squares retained at the two endpoints give at least \(2(1-18^2\tau^2)\Omega\) in total, since
\[
 2\omega_u\Delta_{ui}^2+2\omega_v\Delta_{vi}^2
 \ge4\sqrt{\omega_u\omega_v}\,\Delta_{ui}\Delta_{vi}
 \ge2(1-18^2\tau^2)\Delta_{ui}\Delta_{vi}.
\]

To bound the contributions from \(F_u x_{ui}\Delta_{vi}\) and \(F_v x_{vi}\Delta_{ui}\), set \(b=\Omega/(\Delta(u) \Delta(v))\), taking \(b=0\) if \(\Delta(u) \Delta(v)=0\). For \(\Omega>0\), sample a common neighbor \(i\) with probability \(\Delta_{ui}\Delta_{vi}/\Omega\). Only original vertices have positive weight. Cauchy--Schwarz bounds the mean shortfall,
\[
 \E[\Delta(i)]\ge\frac{\sum_i(\Delta_{ui}^2\Delta_{vi}+\Delta_{ui}\Delta_{vi}^2)}
                         {\Omega}
 \ge\Omega(1/\Delta(u)+1/\Delta(v))=b(\Delta(u)+\Delta(v)).
\]
By \eqref{eq:at-contact}, a positive shortfall at \(ui\) satisfies
\[
 \Delta_{ui}\le x_{ui}\big[\kappa^{-1}-\Delta(u)-(1-\xi \Delta(u))\Delta(i)\big].
\]
The reciprocal of the bracket is increasing and convex in \(\Delta(i)\) wherever the bracket is positive. Restricting the sum to the support of the distribution above and applying Jensen's inequality gives
\[
 \sum_i F_u x_{ui}\Delta_{vi}
 \ge\frac{\kappa F_u\Omega}{1-\kappa[\Delta(u)+b(1-\xi \Delta(u))(\Delta(u)+\Delta(v))]}.
\]
The denominator stays positive throughout \(0\le b\le1\), \(0\le \Delta(u),\Delta(v)\le T-d_0\). The quantity in square brackets increases in all three variables since \(3\xi(T-d_0)<1\), and \(\kappa(T-d_0)[3-2\xi(T-d_0)]<1\). Together the weighted squares and cross terms therefore give at least \(\Lambda\Omega\), where
\[
 \Lambda=2(1-18^2\tau^2)+
 \sum_{j\in\{u,v\}}\frac{\kappa\omega_j F_j}
      {1-\kappa[\Delta(j)+b(1-\xi \Delta(j))(\Delta(u)+\Delta(v))]}.
\]
For \(\Omega=0\) all retained terms are nonnegative, so the bound still holds.

\paragraph{The direct edge.}
At \(u\), the summand for \(uv\) in the excess is \(p_{uv}(1-F_u f/q)\). For the column \(j=v\) in \eqref{eq:first-one}, use \(p_{ui}/h_i=F_uw_{ui}\le F_uT/f\) and the absolute row bound at \(v\) to obtain
\[
 \sum_{\substack{i\ne v\\ui\ {\rm capped}}}p_{ui}W'_{iv}
 \ge -(F_uT/f)(1-h_v)=-(T/f)(F_u-q).
\]
Alternatively, using \(W'_{iv}=1-F_um_i/q_{ui}\) gives
\[
 \sum_{\substack{i\ne v\\ui\ {\rm capped}}}p_{ui}W'_{iv}
 =-q\sum_{\substack{i\ne v\\ui\ {\rm capped}}} A_i(W\mathbf B)_i
 \ge -\frac{D-\xi\Omega+R}{q}-p_{uv}.
\]
Indeed \eqref{eq:competition} evaluates the sum over all \(i\), and omitting the terms for uncapped \(ui\) can decrease the left side by at most \(R/q\).

To combine the estimates, the weighted vacancy is \(\bar F=\omega_uF_u+\omega_vF_v=1-d+18\tau^2\). The shortfall of the direct edge bounds its marginal,
\[
 p_{uv}\frac{T-q}{q}=\Delta_{uv}\le T-d,
 \qquad p_{uv}\le p_*=\frac{q_+(T-d)}{T-q_+}.
\]
Multiply each coefficient bound by \(p_{uv}\), add the direct summand and average over the endpoints. Using \(q\ge q_-\), the loss from the direct edge is at most \(Jp_{uv}+\chi R\), with
\[
 \begin{array}{c|cc}
 &J&\chi\\ \hline
 d\le0.395&\bar F f/q_- -1+(\bar F-q_-)T/f&0\\
 d>0.395&(\bar F f+D)/q_- -1+p_*&p_*/q_-
 \end{array}
\]
The first estimate avoids a factor \(1/(T-q_+)\) when \(q_+\) is close to \(T\). The second benefits from the small upper bound on \(p_{uv}\) when \(d\) is close to \(T\).

Including the losses \(\zeta R\) from mixed edges, \(\gamma R\) from odd paths and \(KS\) from even paths gives
\[
 \sum_i C_i(q)+\Lambda\Omega
 \le H+Jp_{uv}+(\chi+\zeta+\gamma)R+KS .
\]
Thus \eqref{eq:joint-upper} follows from the scalar comparisons
\begin{equation}\label{eq:joint-scalars}
 N>K>0.46,\qquad 2\sigma K>1,\qquad
 Kq_->J,\qquad K>\chi+\zeta+\gamma .
\end{equation}

\subsection{The load constraint at one neighbor}

To relate \(Q_i\) and \(C_i\), use the load at \(i\). The terms in \eqref{eq:single-vacancy} independent of \(\delta\) give the polynomial
\[
 P_i(s)=F_uA+F_vB-2sAB .
\]
Equation~\eqref{eq:single-vacancy} gives \(p_{ui}+p_{vi}\ge P_i(q)-\rho qz\delta\).
The internal weight sum \(L_i\) at \(i\) in \(G-\{u,v\}\) therefore satisfies
\[
 \frac{1-m}{m}\le L_i\le1-x_{ui}-x_{vi}
 \le\min\left\{1-\frac zm,\,1-\frac{P_i(q)-\rho qz\delta}{T}\right\}.
\]
In particular \(0\le z\le1\) and \((1+z)/2\le m\le1\). Since \(P_i\) is nonincreasing, the last bound holds for \(s\in[q,q_+]\) in place of \(q\). Write \(\delta=\theta(1-m)/2\) with \(0\le\theta\le1\), taking \(\theta=0\) when \(m=1\). By \eqref{eq:even-mass},
\[
 T(1-m)\le m(1-\theta/2)[T-P_i(s)+\rho s z\delta].
\]
Equivalently,
\[
 \Psi(s)=2[mP_i(s)-T(2m-1)]+m\theta[T-P_i(s)-\rho s z(1-m-\delta)]\le0.
\]

\paragraph{A uniform upper bound on \(Q_i\).}
The weaker inequality \(\delta\le mL_i-(1-m)\) gives
\[
 mP_i(q_+)\le T(2m-1)-(T-m\rho q_+ z)\delta .
\]
Hence \(T-P_i(q_+)\ge(3T-\rho q_{\max})\delta\), using \(1-m\ge2\delta\). For fixed \(z,m,\delta\), the expression \(Q_i(q_+)\) is largest at \(A=B\) since \(\delta\le m\). Thus \(Q_i(q_+)\le q_+^2 Z^2/4\) with \(Z=z\sqrt{1+\delta/m}\). We have \(Z\le1,\ Z-z\le\delta/2\) by \(z\le m\) and \(\delta\le1-m\). Completing the square in \(A-B\) gives
\[
 (1-d)Z-q_+Z^2/2
 \le P_i(q_+)+\tau^2/(2q_+)+(1-d)\delta/2
 \le T+\tau^2/(2q_+)
\]
since \(3T-\rho q_{\max}>(1-d_0)/2\). To conclude \(Q_i(q)\le Q_i(q_+)<M\), it suffices to check
\begin{equation}\label{eq:joint-max}
 16(1-d)^2 M>(2q_+T+\tau^2+4M)^2.
\end{equation}
Indeed \(M>0\) and the quadratic on the left of the preceding display exceeds \(T+\tau^2/(2q_+)\) at \(2\sqrt M/q_+\). Since \(Z\le1<(1-d)/q_+\), the increasing branch contains \(Z\) and \(Z<2\sqrt M/q_+\).

\paragraph{Monotonicity up to \(q_+\).}
For fixed edge types, we show that \(C_i(s)-KQ_i(s)\) is nonincreasing on \([q,q_+]\). Both \(\ell_{ui}(s)\) and \(\ell_{vi}(s)\) stay positive since \(5q_{\max}/4<f\). For an uncapped edge the two factors in \eqref{eq:uncapped-bound} are nonnegative and nonincreasing. On a capped edge,
\[
 C'_{ui}(s)=\frac{A^2(B+\rho\delta)}m[2s-4T+(1+c)F_u].
\]
The expression in \eqref{eq:local-total} is constant in \(s\). Bounding the bracket by \(L(s)=2s-4T+(1+0.982)(1-d_0)\), we get
\[
 \begin{aligned}
 C_i'(s)&\le \frac{1+9(T-d_0)}{2m}L(s)_+
       [zAB+\rho\delta(A^2+B^2)]\\
 &\le [1+9(T-d_0)]L(q_{\max})_+
       \max\left\{\frac1{4q_{\max}},\frac{\rho}{2q_{\max}}\right\} Q_i'(s)
 \le0.46 Q_i'(s).
 \end{aligned}
\]
The second line uses \(z\le m\) and monotonicity of \(L(s)_+/s\). By \eqref{eq:joint-scalars}, \(K>0.46\). Thus decreasing \(s\) to \(q\) can only increase the difference \(C_i(s)-KQ_i(s)\) and decrease the required lower bound \((N-K)\min\{Q_i(s),(D-M)_+\}\).

\subsection{Polynomial inequalities for the local bounds}\label{app:weights}\label{app:bernstein}

All decimals in this proof denote exact rationals. Write \(\widehat d=100(d-0.39)\) and \(\widehat\tau=100\tau\). The columns give the coefficients of the two slopes \(K,N\) and the bound \(M\) on the contribution of one neighbor.
\begin{center}
\begin{tabular}{@{}crrr@{}}
\toprule
Monomial & \(K\)&\(N\)&\(M\)\\
\midrule
\(1\) & \(0.8466242791\) & \(1.4675097539\) & \(0.0240981524\)\\
\(\widehat d\) & \(0.0017877002\) & \(0.1936486272\) & \(-0.0026147906\)\\
\(\widehat\tau^2\) & \(0.0079590850\) & \(-0.0535771201\) & \(0.0000259131\)\\
\(\widehat d^2\) & \(-0.0809056284\) & \(-0.1892722399\) & \(0.0000571555\)\\
\(\widehat d\widehat\tau^2\) & \(0.0768151595\) & \(-0.1405935969\) & \(-0.0000019994\)\\
\(\widehat d^3\) & \(0.0258035744\) & \(0.0151655011\) & \(0.0000010626\)\\
\(\widehat\tau^4\) & \(-0.0146066877\) & \(0.0028373575\) & \(0.0000000142\)\\
\(\widehat d^2\widehat\tau^2\) & \(0.0499818623\) & \(0.0987246386\) & \(0.0000000306\)\\
\(\widehat d^4\) & \(0.0113474073\) & \(0.0126644808\) & \(-0.0000000203\)\\
\bottomrule
\end{tabular}
\end{center}

\paragraph{Inequalities in the endpoint occupations.}
Use \(p(u)=d_0+(T-d_0)x\), \(p(v)=d_0+(T-d_0)y\) for \(x,y\in[0,1]\). The ten tests below require strict positivity after clearing positive denominators.
\begin{enumerate}
\item Test \(K-0.46,\ N-K,\ 2\sigma K-1\), the difference in \eqref{eq:joint-max}, and \(K-\zeta-\gamma\) on the entire square.
\item Test \(Kq_--J\) on each range in the table for the direct edge. On the upper range also test \(K-\chi-\zeta-\gamma\). For the lower range take the maximum of the cleared polynomial and \(d-0.395\), and for the upper range take the maximum with \(0.395-d\). These tests include the boundary in both ranges.
\item For \eqref{eq:joint-budget} substitute \(\Omega=b\Delta(u) \Delta(v)\), allowing \(b\) to vary independently over \([0,1]\). Compare the right side with \(ND\) and with
\(\max\{KD,KD+2(N-K)(D-M)\}\) separately. Their minimum is exactly the required left side.
\end{enumerate}

\paragraph{Inequalities at one neighbor.}
Use four further unit coordinates \(z,g,t,\theta\),
\[
 A=zg,\qquad B=z(1-g),\qquad m=z+(1-z)(1+t)/2,\qquad
 \delta=\theta(1-m)/2 .
\]
Evaluate \(C_i,Q_i,\Psi\) at \(s=q_+\). When \(z=0\), both \(C_i\) and \(Q_i\) vanish. For \(z>0\) we prove
\[
 \begin{aligned}
 \Psi\le0 &\quad\Longrightarrow\quad C_i\ge KQ_i,\\
 \Psi\le0,\ C_i\le NQ_i &\quad\Longrightarrow\quad C_i-KQ_i\ge(N-K)(D-M).
 \end{aligned}
\]
If \(D\le M\), the first inequality gives \eqref{eq:local-bound}. If \(D>M\), either \(C_i\ge NQ_i\) or the second inequality supplies the full increment. When exactly one edge is uncapped, take it to be \(ui\) by symmetry. For \(z\le1/5\) in this case we prove \(C_i\ge NQ_i\) directly.

To clear the denominators in these comparisons of \(C_i\) and \(Q_i\), multiply each difference by \(2m\) for two uncapped edges and by \(2m^2\) otherwise. In the comparisons with \(KQ_i\) and \(NQ_i\) alone, cancel a factor of \(z^2\) for two capped edges or \(z\) otherwise. Keep the full polynomial for the comparison with the increment.

\paragraph{Proof of the polynomial inequalities.}
On a unit box the Bernstein coefficients of \(\sum_k a_k x^k\) at coordinate degrees \(n_i\) are
\[
 b_j=\sum_{k\le j} a_k\prod_i\frac{\binom{j_i}{k_i}}{\binom{n_i}{k_i}}.
\]
Use the largest degree in each coordinate among the polynomials being compared. The Bernstein basis functions are nonnegative and sum to one. Hence a nonnegative linear combination of two polynomials with strictly positive coefficients proves that their maximum is positive. To prove \(F\ge0\) subject to \(G\le0\) and \(H\le0\), it suffices to find \(a,b\ge0\) such that every coefficient of \(F+aG+bH\) is nonnegative. If all coefficients of \(aG+bH\) are strictly positive, no point in the box satisfies both constraints. The same argument applies with one constraint.

These conditions are rational linear inequalities in at most two multipliers. Whenever they fail, bisect the next coordinate at its midpoint and apply the same comparison on each half. For the ten scalar inequalities, alternating \(x,y\), or cycling through \(x,y,x,y,b\) when \(b\) occurs, suffices to depth ten. For the local inequalities, rescale each stated interval of \(z\) to \([0,1]\) and cycle through \(g,z,x,y,g,z,\theta,t\). Depths \(44,30,38\) suffice with two, one and zero capped edges, respectively. With one capped edge and \(z\le1/5\), the bound \(C_i\ge NQ_i\) holds without subdivision.

The resulting bounds establish \eqref{eq:joint-scalars}, \eqref{eq:joint-max}, \eqref{eq:local-bound} and \eqref{eq:joint-budget}. The contradiction in Appendix~\ref{app:summation} rules out a first equality and proves Lemma~\ref{lem:joint}. \hfill\qed

\section{Computing the weights and sampling the matching}
\label{app:implementation}

In Theorem~\ref{thm:main-algo}, an additive marginal error of \(\eta x_e\) costs at most \(\eta\) in selection rate, even for a rare edge. To preserve stationarity we compute rational weights and sample exactly from their law, both at initialization and in every conditional update.

\subsection{Accuracy of the mixture}

For any vector of targets between zero and \(x\), our algorithm returns rational weights bounded by \(x\) and rational estimates of the resulting edge marginals. On each edge \(e\), both the implemented marginal and its estimate differ from the exact optimum of \eqref{eq:fit} by at most \(\eta x_e\).

Let \(\widehat p_e\) estimate the first marginal \(p_e\) and recall that \(\kappa=\beta/(T-\beta)\). Substitute \(\widehat p_e\) into \eqref{eq:residual} and clip the result to \([0,x_e]\). The second fit uses
\[
 \widehat y_e=\min\{x_e,\max\{0,\kappa(Tx_e-\widehat p_e)\}\}.
\]
The exact target \(y_e\) lies in this interval by \eqref{eq:residual-slack}. Hence
\(\lvert\widehat y_e-y_e\rvert\le\kappa\eta x_e\).

Fix \(e=uv\) with \(y_e>0\). If the fit to \(\widehat y\) attains \(\widehat y_e\), its marginal is at least \(y_e-\kappa\eta x_e\). Otherwise its weight on \(e\) equals \(x_e\). Both target vectors lie between zero and \(x\), so the derivative bounds in Appendix~\ref{alternating-paths} give
\[
 |\Phi_{uv}(\widehat y)-\Phi_{uv}(y)|
 \le\sum_{f\ni u}|\widehat y_f-y_f|+\sum_{f\ni v}|\widehat y_f-y_f|
 \le 2\kappa\eta .
\]
By Lemma~\ref{lem:second}, the new joint vacancy is at least \(\Phi_{uv}(\widehat y)\), while \(\Phi_{uv}(y)>y_e/x_e\) by \eqref{eq:residual-slack}. Multiplying by \(x_e\) gives a marginal of at least \(y_e-2\kappa\eta x_e\) in the new fit. When \(y_e=0\), nonnegativity suffices.

The first fit loses at most \(\eta\) in rate and the second loses at most \((2\kappa+1)\eta\), including the error in the second set of weights. Since the first law is chosen with probability \(\beta/T\), the mixture loses at most
\[
 (\beta/T)\eta+(1-\beta/T)(2\kappa+1)\eta
   =(1+2\beta/T)\eta\le3\eta.
\]
Take \(\eta=\varepsilon/3\) for \(0<\varepsilon<1\). In particular \(\varepsilon=10^{-7}\) gives \(0.3718\).

\subsection{Recovering weights from vertex vacancies}

Remove zero-target edges and assign them weight zero. For each remaining edge \(uv\), write \(t_{uv}=m_v(G-u)\), where \(m_v(H)\) is the vacancy of \(v\) in the induced graph \(H\) at the current weights. Conditioning on the partner of \(u\) gives
\begin{equation}\label{eq:monrec}
 m_u(G)=\left(1+\sum_v w_{uv}t_{uv}\right)^{-1},
 \qquad q_{uv}=m_u(G)t_{uv}.
\end{equation}
All these individual vacancies belong to \([1/2,1]\) because \(w\le x\).

The identity \(m_u(G)+p(u)=1\) determines the common factor \(m_u(G)\) in the joint vacancies at \(u\). Substituting \eqref{eq:capped} suggests an update at each vertex. Holding the current \(t_{uv}\) fixed, solve for \(s_u\) and use it to propose weight \(L_{uv}\),
\begin{equation}\label{eq:iterate}
 s_u+\sum_v\min\{y_{uv},x_{uv}s_ut_{uv}\}=1,
 \qquad L_{uv}=\min\{x_{uv},y_{uv}/(s_ut_{uv})\}.
\end{equation}
The scalar left side increases strictly from at most one at \(1/2\) to at least one at \(1\). Sorting its breakpoints \(y_{uv}/(x_{uv}t_{uv})\) locates the linear piece containing the root. Replace \(w_{uv}\) by \((L_{uv}+L_{vu})/2\) simultaneously on all edges. At the optimum the root is \(m_u(G)\) and both endpoints propose the optimal weight on \(uv\).

\begin{lemma}\label{lem:contract}
In the distance \(\|\log w-\log w'\|_\infty\), the update contracts by a factor at most \(c+c^3=3c-1<6/7\), where \(c=(\sqrt5-1)/2\).
\end{lemma}
\begin{proof}
The two factors in \(s_ut_{uv}\) contribute separately to the contraction constant. For any vertex \(i\) in an induced subgraph \(H\), we claim
\[
 g_i(H):=\|\nabla_{\log w}\log m_i(H)\|_1
 \le \min\{c,(1+c)(1-m_i(H))\}.
\]
At an isolated vertex the derivative vanishes. For the induction step, differentiate \eqref{eq:monrec} at \(u\) in \(G\),
\[
 g_u(G)\le m_u(G)\sum_v w_{uv}t_{uv}(1+g_v(G-u)).
\]
Using \(g_v(G-u)\le c\) proves the second bound. Using \(g_v(G-u)\le(1+c)(1-t_{uv})\) instead and subtracting \(c\) gives
\[
 g_u(G)-c\le m_u(G)\left(\sum_v w_{uv}t_{uv}[2-(1+c)t_{uv}]-c\right)\le0
\]
since \(t[2-(1+c)t]\le1/(1+c)=c\) and \(\sum_v w_{uv}\le1\).

On a piece of \eqref{eq:iterate} where \(I\) indexes the terms equal to \(x_{uv}s_ut_{uv}\), implicit differentiation gives
\begin{align*}
 \|\nabla_{\log w}\log s_u\|_1
 &\le\frac{\sum_{v\in I}x_{uv}t_{uv}g_v(G-u)}
             {1+\sum_{v\in I}x_{uv}t_{uv}}\\
 &\le\max_{1/2\le t\le1}\frac{t\min\{c,(1+c)(1-t)\}}{1+t}
 =c^3.
\end{align*}
Here \(\sum_{v\in I}x_{uv}\le1\), and the function increases up to \(t=c\) and decreases thereafter. On every smooth piece the log of a proposal therefore has derivative norm at most \(c^3+c\), including where the proposal is constant.

Along a line segment in log weights the scalar root is continuous. For each choice of \(I\) its formula is analytic on a neighborhood of the segment. Distinct formulas either coincide throughout or intersect only finitely often. Integrating over the pieces gives the same Lipschitz bound on the segment. Finally, if two positive proposals each change by a factor between \(e^{-h}\) and \(e^h\), so does their arithmetic mean. \qed
\end{proof}

\paragraph{Rounding the vacancy estimates.}
Choose an even integer \(D\). For each vacancy use Proposition~\ref{prop:walk} below with \(b=1\) and error \(1/D\), project to \([1/2,1]\), then round down to a multiple of \(1/D\). The absolute error is at most \(2/D\), hence the log error is at most \(4/D\). Regarding the \(t_{uv}\) as independent inputs in \eqref{eq:iterate}, the derivative norm of \(\log s_u\) with respect to their logarithms is
\[
 \frac{\sum_{v\in I}x_{uv}t_{uv}}{1+\sum_{v\in I}x_{uv}t_{uv}}\le\tfrac12.
\]
Rounding therefore perturbs one update by at most \(6/D\) in log distance. Every proposal and every optimal weight lie in \([y_e,\min\{x_e,4y_e\}]\). Starting at \(y\), the initial distance to the optimum \(w^*\) is at most \(\log4<2\). Summing the geometric series from Lemma~\ref{lem:contract} gives
\[
 \|\log w^{(k)}-\log w^*\|_\infty
 \le 2(6/7)^k+42/D .
\]

The marginal on \(uv\) is the product \(w_{uv}m_u(G)t_{uv}\). Its log derivative norm is at most \(1+2c\), and rounding both vacancy factors adds at most \(8/D\) to the log error. Let \(p_e\) be the optimal marginal and \(\widehat p_e\) the estimate using the rounded factors. Then
\[
 \max_e\frac{|\widehat p_e-p_e|}{x_e}
 \le (1+2c)[2(6/7)^k+42/D]+8/D
 \le 6(6/7)^k+128/D.
\]
The same bound holds for the actual marginal at \(w^{(k)}\), without rounding the factors. All three quantities are at most \(x_e\), and for positive values \(|a-b|\le\max\{a,b\}|\log(a/b)|\). Zero targets have zero error. Choose \(6(6/7)^k\le\eta/2\) and \(D\ge256/\eta\). We can make both choices by rational comparisons. Each proposal uses only the fixed inputs and the latest rounded vacancies, so the bit lengths of the weights stay polynomial in the input length and \(\log D\).

\subsection{Computing a vacancy without a degree bound}
\label{app:walk}

\begin{proposition}\label{prop:walk}
For every fixed positive rational \(b\), consider matching laws with nonnegative rational weights whose sum at each vertex is at most \(b\). There is a deterministic algorithm computing any vertex vacancy to additive error \(\gamma\in(0,1)\) in time polynomial in the input length and \(1/\gamma\), with no restriction on the maximum degree.
\end{proposition}

We adapt the method of Yin and Zhang \cite[Proposition 4 and Lemma 5]{YZ} for uniform weights. To avoid branching over all neighbors at every level of \eqref{eq:monrec}, we count short closed walks by tracking which earlier vertices their continuations must avoid.

\paragraph{A polynomial in the adjacency matrix.}
Aggregate parallel weights. Root the tree of simple paths from \(v\) at the path \(o=(v)\). Give a link that extends a path along \(ij\) weight \(\sqrt{w_{ij}}\) and denote the symmetric adjacency matrix by \(A\). The operator summing over children with these weights has norm at most \(\sqrt b\) by Cauchy--Schwarz, since child sets are disjoint. Thus \(\|A\|\le2\sqrt b\).
The root diagonal of \((I+\mathrm i A)^{-1}\) equals \(m_v(G)\). Indeed a Schur complement at the root gives \eqref{eq:monrec} with each \(t_{vi}\) replaced by the corresponding child diagonal in its subtree. That subtree uses the graph with \(v\) deleted, so induction proves the identity. Bipartiteness makes the diagonal of \(A(I+A^2)^{-1}\) zero. Multiplying by \(I-\mathrm i A\) therefore gives
\[
 m_v(G)=[(I+A^2)^{-1}]_{oo}.
\]

The spectrum of \(A^2/(4b)\) lies in \([0,1]\). On this interval approximate \((1+4bx)^{-1}\) by the finite geometric sum
\[
 p_L(x)=\frac{1}{1+4b}\sum_{j=0}^L
 \left(\frac{4b}{1+4b}\right)^j(1-x)^j
 =\sum_{k=0}^L c_k x^k .
\]
The omitted geometric tail is at most \((4b/(1+4b))^{L+1}\). Take the least \(L\ge1\) making the bound at most \(\gamma/2\), so \(L=O_b(\log(2/\gamma))\). The sum of the absolute power coefficients is at most \(2^L\), since the nonnegative weights on \((1-x)^j\) sum to at most one. By the spectral theorem, the same error bound holds at the root diagonal. It remains to compute the first \(L\) moments to sufficient accuracy.

\paragraph{Walks and forbidden vertices.}
For a path \(h\) ending at \(i\), let \(U_k(h)\) be \((4b)^{-k}\) times the total weight of walks of length \(2k\) from \(h\) back to \(h\) in its descendant tree. In particular \(U_k(o)=[(A^2/(4b))^k]_{oo}\). Let \(P\) be the transition matrix with \(P_{ia}=w_{ia}/b\) for \(a\ne i\), assigning the remaining probability to \(P_{ii}\). A nonempty walk first extends \(h\) to \(ha\), makes a closed walk there, returns along the same link, then makes a closed walk at \(h\). Splitting at the first return gives \(U_0=1\) and
\begin{equation}\label{eq:walk}
 U_{k+1}(h)=\tfrac14\sum_{j=0}^k U_{k-j}(h)
    \sum_{a\sim i,\,a\notin h}P_{ia}U_j(ha).
\end{equation}
The recursion uses only rational numbers. It defines \(U_k\) even on histories with repetitions, which we will need to measure approximation error.

At fixed endpoint \(i\), each \(U_k\) is a nonnegative linear combination of indicators \(G_S(h)\) that the history avoids a set \(S\). Indeed \(G_S(ha)=\mathbf1_{\{a\notin S\}}G_S(h)\) and \(G_SG_T=G_{S\cup T}\). The sum of coefficients is at most
\[
 B_k=\frac{\binom{2k}{k}}{(k+1)4^k}\le1
\]
by induction using \(B_0=1\), \(4B_{k+1}=\sum_{j=0}^k B_j B_{k-j}\) and the row sums of \(P\).

\paragraph{Approximating sums of indicators.}
We retain at most \(M\) indicators per sum. Consider a Markov chain from \(v\) with transition matrix \(P\). For each depth \(\ell\) and endpoint \(i\) of positive probability, form the sum for \(U_k\) from retained sums of lower orders using \eqref{eq:walk}. Process the triples \((\ell,i,k)\) with \(\ell+k\le L\) in increasing order of \(k\). Measure the error from shortening in the conditional \(L^2\) norm given endpoint \(i\) at time \(\ell\). The inner product of \(G_S,G_T\) equals the conditional probability of avoiding \(S\cup T\). Compute the numerator by killing the chain on this union at the initial state and after each of the \(\ell\) transitions, and divide the surviving probability at \(i\) by the unrestricted probability at \(i\).

If a sum \(g\) with total coefficient \(B>0\) has more than \(M\) terms, choose \(M\) indicators with repetition as follows. Starting with \(D_0=0\), at step \(r\) choose an indicator \(G\) from the sum minimizing \(\|D_{r-1}+BG-rg\|_2^2\) and put \(D_r=D_{r-1}+BG\). Under a random choice proportional to the coefficients, \(\E[BG]=g\), and hence
\[
 \E\|D_{r-1}+BG-rg\|_2^2
 \le\|D_{r-1}-(r-1)g\|_2^2+B^2 .
\]
The minimizing choice does at least as well. Thus \(D_M/M\) has error at most \(B/\sqrt M\) and the same total coefficient. Shorter sums and zero sums need no change. The bound \(B_k\) continues to hold both before and after shortening.

\paragraph{Error in the vacancy estimate.}
Let \(e_{\ell,k}\) be the mean absolute error of the retained sum for \(U_k\) at time \(\ell\), averaged over all histories of the unconditioned chain. Averaging the conditional bounds gives a contribution at most \(B_k/\sqrt M\) from shortening. For the product in \eqref{eq:walk}, bound each factor in turn by its coefficient sum while taking the error of the other. Dropping the avoidance indicator on the nonnegative errors in the inner sum bounds their average by one full Markov transition. Consequently
\begin{align*}
 e_{\ell,k+1}
 &\le B_{k+1}/\sqrt M+
 \tfrac14\sum_{j=0}^k(B_j e_{\ell,k-j}+B_{k-j}e_{\ell+1,j})\\
 &\le (k+1)B_{k+1}/\sqrt M .
\end{align*}
The last line follows by induction from \(e_{\ell,0}=0\) and the recurrence for \(B_k\). At time zero the history is deterministic. The error in the polynomial evaluation is therefore at most \(2^L L/\sqrt M\). Taking \(M=\lceil(2^{L+1}L/\gamma)^2\rceil\) leaves at most \(\gamma/2\) error in addition to the polynomial approximation error.

For fixed \(b\), both \(2^L\) and \(M\) are polynomial in \(1/\gamma\). Each sum has at most \(O(L|V|M^2)\) terms before shortening. There are \(O(|V|L^2)\) triples, and each squared norm uses polynomially many conditional probabilities. For a common denominator \(D_P\) of the entries of \(P\), the coefficients at order \(k\) have denominators dividing \((4D_P M)^k\) by \eqref{eq:walk} and one shortening at each triple. Walk probabilities at depth \(\ell\) have denominators dividing \(D_P^\ell\). Thus the arithmetic has polynomial bit complexity, proving Proposition~\ref{prop:walk}. \hfill\qed

Successive deletions also express \(1/Z_G\) as a product of vacancies, each at least \(1/(1+b)\). Absolute error \(\gamma/[4(1+b)|V|]\) per factor gives total log error at most \(\gamma/2\), hence a deterministic fully polynomial approximation scheme for \(Z_G\) at fixed \(b\).

\subsection{Exact sampling and the online update}

After fitting both laws, integrate out private edges and split bundle weights in proportion to the original \(x_e\), as in Sects.~\ref{sec:model} and~\ref{sec:rule}. The resulting rational weights on the original labels satisfy \(w_e\le x_e\), and each label inherits the selection rate of its bundle.

To draw the status of a vertex \(v\), propose vacancy with weight one or an incident edge \(vi\) with weight \(w_{vi}\). Accept vacancy immediately. For a proposed edge, draw the status of \(i\) recursively in \(G-v\). Accept \(vi\) if \(i\) is vacant, and otherwise restart at \(v\) with fresh randomness. The accepted outcomes have relative weights \(1,w_{vi}m_i(G-v)\). Equation~\eqref{eq:monrec} and induction on the vertex count give the exact status distribution. To sample a full matching, delete \(v\) and its partner if any, then sample the remaining graph afresh. The product weights on that graph give exactly the conditional law.

With \(a=\sum_i w_{vi}\le1\), a trial succeeds with probability at least \((1+a/2)/(1+a)\) and makes a recursive call with probability \(a/(1+a)\). By restarting on failure, the expected number of direct recursive calls per status draw is at most \(a/(1+a/2)\le2/3\). The expected total number of calls is at most three. Rejection sampling of uniform integers implements the rational choices in expected polynomial time with fair bits.

Choose the first law with probability \(\beta/T\) and the second otherwise. Draw a matching exactly from the chosen law. When an active edge \(e\) with \(x_e>0\) arrives, remove its old status and, if both endpoints are vacant, insert it with probability \(w_e/[(1+w_e)x_e]\). An inactive edge is removed unconditionally. The resulting insertion probability given the other edges is exactly the conditional probability under that component, by Sect.~\ref{sec:model}. Thus every order preserves the same mixture.

\section{Limiting path counts}\label{app:upper}
Before adding terminals to the stars of Sect.~\ref{sec:upper}, we derive \eqref{eq:joins} for the limiting frequencies and bound the contribution of long paths.

Projecting away the probes preserves the insertion bounds for the remaining edges by summing \eqref{eq:cap}. The odds bound for an arm after merging labels is
\[
 H_n=\frac{n-1}{n+1}\quad\text{for simple arms},\qquad
 H_n=\frac{n(n-1)}{2n^2-n+1}\quad\text{for split arms}.
\]
The second bound sums the odds of the \(n\) labels. The two bounds tend to \(H=1\) and \(H=1/2\), respectively.

The counting argument in Sect.~\ref{sec:upper} gives \eqref{eq:joins} for almost every limiting sequence, even when the frequencies remain random. Indeed, take a weakly convergent subsequence of their laws on the compact product of unit intervals, with selection guarantees tending to \(\alpha\). Weight each deletion count by a nonnegative continuous function \(f\) of the frequencies involved. Deleting one edge changes only a bounded number of paths, so evaluating \(f\) on either side of the deletion changes the normalized sum by \(o(1)\). For example, for \(k=i+j+1\) we obtain
\(\E[f(2a_k-a_i a_j)]\le0\). Taking \(f=(2a_k-a_i a_j)_+\) proves the first inequality almost surely. The other comparisons follow in the same way, and there are only countably many of them.

A path left by deleting a cycle edge has only one possible closing edge. Thus the expected number of vertices on cycles, including cycles of length two, is at most \(n/(4n-1)\). With \(i=0\), the finite deletion counts give, for \(k\ge1\),
\[
 \E a_k\le\tfrac{2n}{4n-1}\E a_{k-1},\quad
 \E b_k\le\tfrac{2n}{4n-1}\E b_{k-1},\quad
 \E c_k\le\tfrac{n}{2(4n-1)}\E b_{k-1}.
\]
The expected fraction of stars on paths longer than \(K\) therefore tends to zero uniformly as \(K\to\infty\). A path with \(k\) cross edges contains \(k+1\) stars. Let \(Y\) and \(Z\) be the numbers of selected arms and cross edges per star,
\[
 Y=\sum_{k\ge0}(b_k+2c_k),\qquad Z=\sum_{k\ge0}k(a_k+b_k+c_k).
\]
Counting stars almost surely and selected edges in expectation gives
\[
 \sum_{k\ge0}(k+1)(a_k+b_k+c_k)=1,\qquad
 \E(a_0,Y,2Z)\ge\alpha(1,1,1).
\]
Indeed, conditional on the other edges, a probe can be selected only on an empty star and then with probability at most \(1/n\). The other two coordinates count selected arms and cross-edge endpoints per star. The corresponding activation totals per star both equal \(1-1/n\).

For \(u=a_0,\ v=b_0,\ t=a_1\) and any upper bound \(b\) on \(b_1\), the three generating functions for \(a_k,b_k,c_k\) are bounded coefficientwise by
\begin{equation}\label{eq:path-series}
 A(q)=\frac{u+tq}{1-tq^2/2},\qquad
 B(q)=\frac{v+bq}{1-tq^2/2},\qquad C(q)=\frac{vq}{8}B(q).
\end{equation}

Indeed, \(i=1\) in the first two comparisons of \eqref{eq:joins} gives the common ratio \(t/2\) for steps of length two. The last series uses \(i=0\) in the third comparison.

\section{Upper bounds from paths ending at terminals}\label{app:terminals}
We prove Theorem~\ref{thm:upper} by bounding a weighted average of four selection rates. The fourth rate measures how often a terminal obtains a leaf. It is constrained by both the number of unused terminals and the number of free ends of shorter paths.

\paragraph{Adding terminals.}
Join each of \(\varepsilon n\) new vertices, called \emph{terminals}, to every leaf. Of the \(n\) leaves left free by the arms, a fraction \(\chi=1-\varepsilon\) will remain after we match all terminals. Take \(n\) with \(\varepsilon n\) integral and \(\chi n\) even. With probability \(1/n\) take all probes. Otherwise choose one arm at each star independently and uniformly, match the terminals uniformly to distinct unused leaves and pair the remaining \(\chi n\) leaves uniformly. For split arms choose a label uniformly. This matching gives an activation vector in \(P(G)\) with the original arm and probe activations. Each terminal edge has activation \((1-1/n)/(2n)\). Each cross edge has activation \(\chi/(4n)\), since conditional on the chosen arms two fixed unused leaves are matched together with probability \(\chi/(n-1)\).

\paragraph{Counting marked paths.}
Erase the probes and merge parallel arms. Call each selected terminal edge a \emph{mark} on its path. We continue to divide all path counts by \(n\). For paths with \(k\) cross edges the possible frequencies are
\[
\begin{array}{c|ccc}
  &\text{no arm}&\text{one arm}&\text{two arms}\\ \hline
 \text{no mark}&a_k&b_k&c_k\\
 \text{one mark}&U_k&V_k&\\
 \text{two marks}&W_k&&
\end{array}
\]
An isolated star can have two marks or one mark and an arm, but \(c_0=0\). Let \(\tau\) be the number of unused terminals divided by \(n\).

The cross-edge odds are now \(\chi/(4n-\chi)\). Thus for unmarked paths the right sides of the three joining inequalities in \eqref{eq:joins} acquire a factor \(\chi\). The arm inequalities stay the same. With \(k=i+j+1\) and \(l\ge0\) the marked paths satisfy
\begin{align}
 2U_k&\le\chi U_i a_j,\qquad 4V_k\le\chi U_i b_j,\qquad
 8W_k\le\chi U_i U_j,\label{eq:markcut}\\
 U_l&\le\tau a_l,\quad 2V_l\le\tau b_l,\quad
 4W_l\le\tau U_l,\quad V_l\le H U_l.\label{eq:markdel}
\end{align}
For \eqref{eq:markcut} orient a singly marked path from the mark and cut its \((i+1)\)-st cross edge. The marked segment has one possible joining leaf. The other segment has two if it has no arm and one otherwise. With two marks the path has two orientations and each segment has one joining leaf. For \eqref{eq:markdel}, a terminal edge has odds asymptotic to \(1/(2n)\) and there are \(n\tau\) available terminals. The receiving path has two, one or one free ends, respectively, in the first three comparisons. A path with two marks allows two deletions. Deleting the arm gives the last comparison.

As in Appendix~\ref{app:upper}, weighting deletion counts by continuous functions gives these inequalities almost surely in every subsequential limit. Cycles have \(O(1)\) expected vertices. The successive expectation ratios for \(a_k,b_k\) are at most \(2n\chi/(4n-\chi)\), and \(\E c_k=O(\E b_{k-1})\). The finite versions of \eqref{eq:markdel} transfer the geometric tail bounds to marked paths.

\paragraph{Four demands on the leaves.}
Write \(P_k=a_k+b_k+c_k+U_k+V_k+W_k\). Each path of length \(k\) uses \(k+1\) stars, so \(\sum_k(k+1)P_k=1\). As before, \(Y\) and \(Z\) count selected arms and cross edges per star. Let \(Q\) count marks per star. Then
\[
 Y=\sum_k(b_k+2c_k+V_k),\quad Z=\sum_k kP_k,\quad
 Q=\sum_k(U_k+V_k+2W_k)=\varepsilon-\tau.
\]
Per star, the total activation probabilities of arms, cross-edge endpoints and marks tend to \(1,\chi,\varepsilon\), respectively. A probe requires an empty star. Hence a limiting guarantee \(\alpha\) requires
\begin{equation}\label{eq:markscores}
 \E(a_0,Y,2Z,Q)\ge \alpha(1,1,\chi,\varepsilon).
\end{equation}
Use the positive weights \(s,y,z\) in the table and put \(\ell=1-s-y>0\). The parameter \(\rho\) separates two ranges of terminal vacancy below.
\begin{center}
\begin{tabular}{@{}cccrrr@{}}
\toprule
\(H\)&\(\varepsilon\)&\(\rho\)&\(s\)&\(y\)&\(z\)\\
\midrule
\(1\)&\(3/500\)&0.74&0.366090695306&0.306729578142&0.399678837689\\
\(1/2\)&\(1/250\)&0.66&0.366567820135&0.306783480187&0.400073043180\\
\bottomrule
\end{tabular}
\end{center}
For \(D=\cU\) in the first row and \(D=\cM\) in the second, it suffices to prove
\[
 S:=s a_0+yY+2\ell Z+zQ<h,\qquad
 h:=D[1+(z-\ell)\varepsilon].
\]
Indeed, \eqref{eq:markscores} gives \(\E S\ge\alpha[1+(z-\ell)\varepsilon]\).

\paragraph{Bounding paths of all lengths.}
Multiplying each frequency by \(\chi\) absorbs the extra factor in every join. Put \(u=\chi a_0,\ v=\chi b_0,\ t=\chi a_1=u^2x/2\), with \(0\le x\le1\). Then
\[
 v\le2Hu,\qquad u+v+u^2x\le\chi,\qquad
 \chi b_1\le b:=\min(uv/2,2Ht).
\]
Use \eqref{eq:path-series} with these parameters to bound the scaled unmarked frequencies. For marked paths put \(\theta=\chi U_0/\tau\in[0,u]\), using zero if \(\tau=0\). On a range with \(\tau\le\sigma\varepsilon\), the scaled frequencies \(\chi U_k,\chi V_k,\chi W_k\) are bounded coefficientwise by \(\tau L,\tau J,\tau F\), where
\[
 L(q)=\frac{\theta+\min(t,\theta u/2)q}{1-tq^2/2},\quad
 J(q)=\min(v/2,H\theta)+\frac{vq}4L(q),\quad
 F(q)=\frac{\sigma\varepsilon}4L(q).
\]
For example, deleting the mark from a path counted by \(U_1\) gives \(\chi U_1\le\tau t\), whereas cutting its cross edge gives \(\chi U_1\le\tau \theta u/2\). Cutting off a one-edge segment bounds the remaining coefficients of \(L\). For \(J\), use both deletions at length zero and cut off a single star with one arm at positive lengths. For \(F\), use \(4W_k\le\tau U_k\) and \(\tau^2\le\sigma\varepsilon\tau\).

\paragraph{Using both counting identities.}
Evaluate the series and their derivatives at one. The left column gives the bounds for cross edges, stars and score on unmarked paths. The right column gives the corresponding bounds, including the mark count \(M\), on marked paths per unit of \(\tau\). All use the scaling by \(\chi\).
\begin{align*}
 T&=A'+B'+C',& T_m&=L'+J'+F',\\
 N&=A+B+C+T,& N_m&=L+J+F+T_m,\\
 R&=su+y(B+2C)+2\ell T,& R_m&=yJ+2\ell T_m+zM,\\
 && M&=L+J+2F.
\end{align*}
To apply the bounds on path frequencies, first subtract \(\lambda\sum_k(k+1)P_k+\mu Q\) from \(S\). We can add back its exact value \(\lambda+\mu(\varepsilon-\tau)\). For \(0\le\lambda\le4\ell/3,\ \mu\le0.15\), all coefficients to which we apply upper bounds are nonnegative. Indeed \(a_0,b_0,a_1,U_0\) are exact. The first remaining coefficients of \(a,b,c\), at lengths \(2,1,1\), and of \(U,V,W\), at lengths \(1,0,0\), are
\[
\begin{array}{lll}
 4\ell-3\lambda,& y+2\ell-2\lambda,&2y+2\ell-2\lambda,\\
 z-\mu+2\ell-2\lambda,&z-\mu+y-\lambda,&2(z-\mu)-\lambda .
\end{array}
\]
Both rows of weights give nonnegative values, and each coefficient increases by \(2\ell-\lambda\) per additional cross edge. It follows that
\begin{equation}\label{eq:markweighted}
 \chi(h-S)\ge G-\mu\chi\varepsilon-\tau(R_m-\lambda N_m-\mu K),
\end{equation}
where \(G=\chi h-R+\lambda(N-\chi)\) and \(K=\chi+M>0\).

\paragraph{Checking the possible endpoints.}
For fixed \(u,v,x\), the only changes of slope in the marked series occur at \(\theta=ux\) and \(\theta=v/(2H)\). It therefore suffices to check
\(\Theta=\{0,ux,v/(2H),u\}\). In each range below we use a common \(\lambda\) for all the stated tests.

For \(0\le\tau\le\rho\varepsilon\), take \(\sigma=\rho\). Cancel the last term of \eqref{eq:markweighted} by taking \(\mu=(R_m-\lambda N_m)/K\) at the actual \(\theta\). The conditions for a positive gap and an admissible \(\mu\) are
\[
 GK-\chi\varepsilon(R_m-\lambda N_m)>0,\quad
 0.15K>R_m-\lambda N_m\quad(\theta\in\Theta).
\]
Both expressions are affine between successive endpoints, since \(G\) is independent of \(\theta\).

For \(\rho\varepsilon\le\tau\le\varepsilon\), take \(\sigma=1,\ \mu=0.06\). The right side of \eqref{eq:markweighted} is affine separately in \(\tau\) and in \(\theta\) between its breakpoints. The tests are
\[
 G-\mu\chi\varepsilon-\varepsilon r(R_m-\lambda N_m-\mu K)>0
 \quad(\theta\in\Theta,\ r\in\{\rho,1\}).
\]

To prove these inequalities, parametrize the two regions where the minimum defining \(b\) takes a fixed form. For \(u,d,e\in[0,1]\), set
\[
 (x,v)=
 \begin{cases}
 (d,2Hude)&\text{if } b=uv/2,\\
 (de,2Hud)&\text{if } b=2Ht .
 \end{cases}
\]
In each case the two breakpoints have a fixed order. Multiply the test involving \(GK\) by \((1-t/2)^4\) and all other tests by \((1-t/2)^2\). The common coordinate degrees in the two cases are \((10,6,4),(10,6,5)\) for the lower vacancy range and \((5,3,2),(5,3,3)\) for the upper range. Every Bernstein coefficient is affine in \(\lambda\). On each box intersect \([0,4\ell/3]\) with the intervals where all coefficients of all eight tests are positive. A nonempty intersection proves the required signs. A box is infeasible if all coefficients of \(u+v+u^2x-\chi\) are positive. Bisecting at the midpoint in cyclic order \(u,d,e\) gives one of these two conditions on every box by depth \(39\), for both vacancy ranges and both graph families. Thus \eqref{eq:markweighted} gives \(S<h\), proving Theorem~\ref{thm:upper}. \hfill\qed

\end{document}